\documentclass[aps,prl,reprint,amsmath,amssymb,nofootinbib]{revtex4-2}
\usepackage[T1]{fontenc}
\usepackage{lmodern,amsmath,amssymb,booktabs,graphicx,tikz,adjustbox}
\usepackage[colorlinks=true,linkcolor=black,citecolor=black,urlcolor=blue!55!black]{hyperref}
\usetikzlibrary{arrows.meta,positioning,decorations.markings,calc,fit}
\definecolor{flink}{HTML}{39796C}
\newcommand{\SU}{\mathrm{SU}}\newcommand{\Sp}{\mathrm{USp}}\newcommand{\SO}{\mathrm{SO}}\newcommand{\U}{\mathrm U}
\newcommand{\tens}{\mathsf T}\newcommand{\Tr}{\operatorname{Tr}}\newcommand{\tr}{\operatorname{tr}}
\newcommand{\cof}{\operatorname{cof}}\newcommand{\Pf}{\operatorname{Pf}}

\newcommand{\rsc}{R_{\mathrm{sc}}}
\newcommand{\papertitle}{Lagrangians for the \(E_8\) Minahan--Nemeschansky\\ and other rank-one \(\mathcal N=2\) SCFTs}
\definecolor{goldink}{HTML}{936317}
\definecolor{gblue}{HTML}{2A578F}
\definecolor{spink}{HTML}{317868}
\tikzset{
  coloredge/.style={draw=black!83,line width=.67pt},
  e/.style={coloredge},
  ed/.style={coloredge,-{Stealth[length=3.4pt,width=3.4pt]}},
  ff/.style={draw=flink,line width=.82pt},
  fa/.style={ff,-{Stealth[length=3.4pt,width=3.4pt]}},
  suq/.style={circle,draw=gblue,double=white,double distance=1.35pt,fill=gblue!7,
    line width=.65pt,minimum size=8.6mm,inner sep=1.6pt},
  spq/.style={circle,draw=spink,fill=spink!9,line width=.85pt,minimum size=8.6mm,inner sep=2pt},
  qbox/.style={rectangle,draw=goldink,fill=yellow!9,minimum height=5.1mm,line width=.72pt,inner sep=2.5pt},
  labelq/.style={fill=white,inner sep=.65pt,font=\footnotesize},
  un/.style={circle,draw=black!85,fill=white,line width=.65pt,minimum size=4.6mm,inner sep=1pt},
  outtensor/.style={postaction={decorate},decoration={markings,
    mark=at position .30 with {\arrow{Stealth[length=2.5pt,width=2.5pt]}},
    mark=at position .70 with {\arrowreversed{Stealth[length=2.5pt,width=2.5pt]}}}},
  intensor/.style={postaction={decorate},decoration={markings,
    mark=at position .26 with {\arrowreversed{Stealth[length=2.5pt,width=2.5pt]}},
    mark=at position .74 with {\arrow{Stealth[length=2.5pt,width=2.5pt]}}}},
  arr/.style={-{Stealth[length=5pt]},line width=.75pt,draw=black!78}}
\definecolor{fieldcharge}{HTML}{123A70}
\newcommand{\chargedfield}[2]{\ensuremath{#1\,{\color{fieldcharge}\mathsf{#2}}}}
\newcommand{\efield}[4]{\chargedfield{#1}{\ifcase\eframe\relax #2\or #3\or #4\fi}}
\newcommand{\EQ}[1]{%
\def\eframe{#1}%
\def\chargedfield##1##2{\ensuremath{##1\,{\color{fieldcharge}\scriptstyle\mathsf{##2}}}}%
\begin{tikzpicture}[x=1.03cm,y=1cm,font=\footnotesize,baseline=(Z.center)]
\ifcase#1\def\cn{3}\def\fn{5}\def\hn{2}\or
  \def\cn{5}\def\fn{6}\def\hn{2}\or
  \def\cn{7}\def\fn{8}\def\hn{4}\fi
\node[suq](Z) at (0,0){$\cn$};
\node[qbox](F) at (0,2.1){$\fn$};
\node[spq](H) at (2.56,0){$\hn$};
\node[qbox](o) at (-2.77,0){$1$};
\ifnum#1=0
  \node[qbox](U) at (0,-2.08){$1_d$};
\else
  \node[suq,minimum size=7.1mm](U) at (0,-2.08){$2$};
  \node[qbox](L) at (-1.63,-1.05){$2_{\rm fake}$};
  \ifnum#1=1
    \node[qbox,minimum width=5.1mm](I) at (-3.03,1.44){$1$};
    \draw[ff] (I.130) .. controls +(-.24,.57) and +(.24,.57) .. (I.50);
    \draw[ff] (I.144) .. controls +(-.55,.18) and +(-.55,-.18) .. (I.216);
    \draw[ff] (I.230) .. controls +(-.24,-.57) and +(.24,-.57) .. (I.310);
    \node[labelq,anchor=east] at (-3.45,2.01){\chargedfield{M_+}{4/3}};
    \node[labelq,anchor=east] at (-3.77,1.44){\chargedfield{M_0}{4/3}};
    \node[labelq,anchor=east] at (-3.45,.87){\chargedfield{M_-}{4/3}};
  \else
    \node[qbox,minimum width=5.1mm](I) at (-2.77,1.65){$1$};
    \draw[ff] (I.140) .. controls +(-.62,.31) and +(-.62,-.31) .. (I.220);
    \node[labelq,anchor=east] at (-3.58,1.65){\chargedfield{M}{8/3}};
  \fi
  \draw[ed](L.34) to[bend left=12](Z.210);
  \node[labelq,fill=none] at (-1.07,-.24){\efield{C}{}{1/15}{1/7}};
  \draw[ed](L.12) to[bend right=12](Z.229);
  \node[labelq,fill=none] at (-.57,-1.02){\efield{C_d}{}{7/5}{31/21}};
  \draw[fa](F.221)--node[labelq,fill=none,pos=.53,left,xshift=-2pt]{\chargedfield{R}{5/3}}(L.135);
  \draw[e](L)--(U.150);
  \node[labelq,fill=none] at (-.57,-1.33){\efield{R_d}{}{1/3}{-1/3}};
\fi
\draw[ed,preaction={draw=white,line width=2.5pt,-}](o)--node[labelq,above,pos=.34]{\efield{D}{2/9}{2/5}{-6/7}}(Z);
\draw[ed](Z)--node[labelq,right]{\efield{Q}{4/9}{4/15}{4/21}}(F);
\draw[ed](Z)--node[labelq,right,pos=.59]{\efield{Q_d}{4/9}{4/15}{6/7}}(U);
\draw[ed](H.157) to[bend right=10]node[labelq,above]{\efield{\Phi}{8/9}{16/15}{8/7}}(Z.24);
\draw[ed](H.203) to[bend left=10]node[labelq,below,pos=.49]{\efield{\widehat{\Phi}}{2/9}{2/5}{10/21}}(Z.336);
\draw[e,outtensor](Z.300) .. controls +(.35,-.67) and +(.80,-.37) .. (Z.324);
\node[labelq] at (.86,-.93){\efield{A}{8/9}{8/15}{8/21}};
\draw[fa](F.195)--node[labelq,pos=.49,above left]{\efield{P}{4/3}{4/3}{8/3}}(o.58);
\draw[ed](F)--node[labelq,above right]{\chargedfield{S}{2/3}}(H);
\draw[e](H)--(U);
\node[labelq] at (1.73,-1.23){\efield{S_d}{4/3}{4/3}{2/3}};
\ifnum#1=0
 \draw[ff](o)--node[labelq,below left]{\efield{P_d}{4/3}{4/3}{2}}(U);
 \draw[ff](U.230).. controls +(-.52,-.65) and +(.50,-.65) ..(U.310);
 \node[labelq] at (.02,-2.80){\chargedfield{m}{4/3}};
\else
 \draw[e](o.263) .. controls +(.08,-1.03) and +(-1.15,-.09) ..node[labelq,pos=.49,below left]{\efield{P_d}{4/3}{4/3}{2}}(U.185);
\fi
\end{tikzpicture}}
\newcommand{\TQ}[3]{\begin{tikzpicture}[x=1cm,y=1cm,font=\small,baseline=(G.center)]
\def\chargedfield##1##2{\ensuremath{##1\,{\color{fieldcharge}\scriptstyle\mathsf{##2}}}}%
\ifcase#2\or\or\or
 \def\chargeA{8/9}\def\chargeS{2/9}\def\chargeQ{5/9}\or
 \def\chargeA{7/6}\def\chargeS{1/2}\def\chargeQ{5/12}\or
 \def\chargeA{16/15}\def\chargeS{2/5}\def\chargeQ{7/15}\def\chargeZero{4/5}\def\chargePlus{-8/15}\or
 \def\chargeA{1}\def\chargeS{1/3}\def\chargeQ{1/2}\def\chargeZero{5/6}\def\chargePlus{-1/2}\fi
\node[suq](G) at (0,0){$#2$};
\node[qbox](F) at (0,1.75){$\Sp(#3)$};
\draw[ed](G)--node[labelq,right]{\chargedfield{Q}{\chargeQ}}(F);
\draw[e,intensor](G.55) .. controls +(.52,.62) and +(.88,.12) .. (G.12);
\node[labelq,anchor=west] at (.98,.62){\chargedfield{S}{\chargeS}};
\draw[e,intensor](G.348) .. controls +(.88,-.12) and +(.52,-.62) .. (G.305);
\node[labelq,anchor=west] at (.98,-.62){\chargedfield{A}{\chargeA}};
\ifcase#1
 \node[qbox](Y) at (0,-1.75){$\SO(2)_I$};
 \draw[ed](G)--node[labelq,right]{\chargedfield{Q_\star}{8/9}}(Y);
 \draw[ff](Y.315) .. controls +(.60,-.41) and +(.58,.42) .. (Y.45);
 \node[labelq,anchor=west] at (.92,-1.75){\chargedfield{\phi}{4/3}};
\or
 \node[qbox](Y) at (0,-1.75){$\SO(3)_I$};
 \node[qbox](o) at (-2.05,0){$1$};
 \draw[ed](o)--node[labelq,above]{\chargedfield{C}{-1/12}}(G);
 \draw[ed](G)--node[labelq,right]{\chargedfield{Q_\star}{3/4}}(Y);
 \draw[fa](F.west) to[bend right=26]node[labelq,above left]{\chargedfield{P}{5/3}}(o.north);
 \draw[fa](Y.west) to[bend left=26]node[labelq,below left]{\chargedfield{P_\star}{4/3}}(o.south);
\or
 \node[qbox](Yp) at (-.7,-1.75){$1$};
 \node[qbox](Y) at (.7,-1.75){$1$};
 \draw[ed](G.246)--node[labelq,left,pos=.56]{\chargedfield{Q_{\star+}}{\chargePlus}}(Yp.north);
 \draw[ed](G.294)--node[labelq,right,pos=.56]{\chargedfield{Q_{\star0}}{\chargeZero}}(Y.north);
 \draw[fa](F.west) .. controls +(-1.9,-.3) and +(-1.95,.2) .. node[labelq,left,xshift=-1.8pt]{\chargedfield{P}{5/3}}(Yp.west);
 \draw[ff](Yp.240) .. controls +(-.32,-.42) and +(.32,-.42) .. (Yp.300);
 \node[labelq,anchor=west] at (-.46,-2.21){\chargedfield{\sigma}{8/3}};
\fi
\end{tikzpicture}}
\newcommand{\TwoE}{%
\begin{tikzpicture}[x=1cm,y=1cm,font=\footnotesize,baseline=(N1.center)]
\def\chargedfield##1##2{\ensuremath{##1\,{\color{fieldcharge}\scriptstyle\mathsf{##2}}}}%
\node[suq](N1) at (-1.25,0){$3$};
\node[suq](N2) at (1.25,0){$3$};
\node[qbox](o1) at (-3.0,0){$1$};
\node[qbox](o2) at (3.0,0){$1$};
\node[qbox](F) at (0,2.0){$7$};
\draw[ed](o1)--node[labelq,above]{\chargedfield{C_L}{2/9}}(N1);
\draw[ed](o2)--node[labelq,above]{\chargedfield{C_R}{2/9}}(N2);
\draw[e,intensor](N1.30) to[bend left=28]node[labelq,above]{\chargedfield{\widehat{\Phi}}{4/9}}(N2.150);
\draw[e,intensor](N1.330) to[bend right=28]node[labelq,below]{\chargedfield{\Phi}{10/9}}(N2.210);
\draw[ed](N1)--node[labelq,above left]{\chargedfield{Q_L}{4/9}}(F);
\draw[e,outtensor](N2)--node[labelq,above right]{\chargedfield{Q_R}{4/9}}(F);
\draw[fa](F.west) to[bend right=22]node[labelq,above left]{\chargedfield{P_L}{4/3}}(o1.north);
\draw[fa](o2.north) to[bend right=22]node[labelq,above right]{\chargedfield{P_R}{4/3}}(F.east);
\end{tikzpicture}}
\newcommand{\wtwo}{\begin{aligned}
  W={}&\Phi Q_LQ_R\\&+\epsilon_L\epsilon_R\,\Phi\widehat{\Phi}^2\\
      &+P_LC_LQ_L\\&+P_RC_RQ_R .
\end{aligned}}
\newcommand{\wehigh}{\begin{aligned}
  W={}&A(\widehat{\Phi}\Phi+C_dC)\\&+Q\Phi S+QCR\\&+Q_d\widehat{\Phi}S_d+PDQ\\&+P_dDQ_d\\&+Q_dC_dR_d+MR_d^2\\
      &+(Q_dC)^2 .
\end{aligned}}
\newcommand{\wemid}{\begin{aligned}
  W={}&A(\widehat{\Phi}\Phi+C_dC)\\&+Q\Phi S+QCR\\&+Q_d\widehat{\Phi}S_d+PDQ\\&+P_dDQ_d\\&+Q_dC_dR_d+M_+R_d^2\\
      &+M_0R_d(Q_dC)\\&+M_-(Q_dC)^2 .
\end{aligned}}
\newcommand{\wthigh}{\begin{aligned} W={}&AQQJ+Q_{\star0}^{\tens}SQ_{\star0}\\
 &+PQ^{\tens}SQ_{\star+}\\&+\sigma Q_{\star+}^{\tens}SQ_{\star+}\\&+\det S .\end{aligned}}
\newcommand{\wtmid}{\begin{aligned} W={}&A^{ab}Q_{ai}Q_{bj}J^{ij}\\
 &+S^{ab}Q^u_{\star a}Q^v_{\star b}\delta_{uv}\\&+P^iC^aQ_{ai}+P_{\star u}C^aQ^u_{\star a}\\&+\det S .\end{aligned}}
\newcommand{\welow}{\begin{aligned}
 W={}&A\widehat{\Phi}\Phi+Q\Phi S\\
 &+Q_d\widehat{\Phi}S_d+PDQ\\
 &+P_dDQ_d\\
 &+m\,\epsilon_c D(\widehat{\Phi}\widehat{\Phi}).
\end{aligned}}
\newcommand{\wtlow}{\begin{aligned}
 W={}&AQQJ\\&+S^{ab}Q^u_{\star a}Q^v_{\star b}\delta_{uv}\\
     &+\phi\det S .
\end{aligned}}

\newcommand{\tcap}[2]{\refstepcounter{table}\label{#1}\par\smallskip
{\small\noindent TABLE~\thetable.\enspace #2\par}\smallskip}
\newcommand{\topic}[1]{\par\smallskip\noindent\textit{#1.}\enspace\ignorespaces}
\newcommand{\arx}[1]{\href{https://arxiv.org/abs/#1}{arXiv:#1}}

\newcommand{\magstar}[4]{\begin{tikzpicture}[x=.52cm,y=.43cm,baseline=(o.center),
 mag/.style={circle,draw,fill=white,inner sep=.08pt,minimum size=2.70mm,text height=4.5pt,text depth=0pt,font=\scriptsize}]
 \node[mag](o) at (0,0){#1};
 \foreach \r [count=\i] in {#2}{\node[mag](a\i) at (\i,0){\r};\ifnum\i=1\draw(o)--(a1);\else\pgfmathtruncatemacro{\pr}{\i-1}\draw(a\pr)--(a\i);\fi}
 \foreach \r [count=\i] in {#3}{\node[mag](b\i) at (-.96*\i,.70){\r};\ifnum\i=1\draw(o)--(b1);\else\pgfmathtruncatemacro{\pr}{\i-1}\draw(b\pr)--(b\i);\fi}
 \foreach \r [count=\i] in {#4}{\node[mag](c\i) at (-.96*\i,-.70){\r};\ifnum\i=1\draw(o)--(c1);\else\pgfmathtruncatemacro{\pr}{\i-1}\draw(c\pr)--(c\i);\fi}
 \end{tikzpicture}}
\newcommand{\magchain}[3]{\begin{tikzpicture}[x=.56cm,baseline=(v1.center),
 mag/.style={circle,draw,fill=white,inner sep=.08pt,minimum size=2.70mm,text height=4.5pt,text depth=0pt,font=\scriptsize}]
 \foreach \r [count=\i] in {#1}{\node[mag](v\i) at (\i,0){\r};}
 \node[draw,fit=(v#2),inner sep=.55pt](ung){};
 \foreach \r [count=\i] in {#1}{\ifnum\i>1\pgfmathtruncatemacro{\pr}{\i-1}
 \ifnum\i=#2
 \draw[double,double distance=1.05pt](v\pr)--(ung.west);
 \node[inner sep=0pt,font=\tiny] at ($ (v\pr)!.5!(v\i) $){$\boldsymbol{<}$};
 \else\ifnum\i=#3
 \draw[double,double distance=1.05pt](v\pr)--(v\i);
 \node[inner sep=0pt,font=\tiny] at ($ (v\pr)!.5!(v\i) $){$\boldsymbol{>}$};
 \else\ifnum\pr=#2\draw(ung.east)--(v\i);\else\draw(v\pr)--(v\i);\fi\fi\fi\fi}
 \end{tikzpicture}}
\newcommand{\magaw}{\begin{tikzpicture}[x=.79cm,y=.52cm,baseline=(b.center),
 m/.style={circle,draw,fill=white,inner sep=.08pt,minimum size=2.70mm,text height=4.5pt,text depth=0pt,font=\scriptsize}]
 \node[m](a) at (-1,0){1}; \node[m](b) at (0,0){2};
 \node[draw,fit=(b),inner sep=.55pt](ung){};
 \node[m](c) at (1,.65){1}; \node[m](d) at (1,-.65){1};
 \draw[double,double distance=1.05pt](a)--(ung.west);
 \node[inner sep=0pt,font=\tiny] at ($(a)!.5!(b)$){$\boldsymbol{<}$};
 \draw(ung.east)--(c); \draw(ung.east)--(d); \draw(c)--(d);
\end{tikzpicture}}

\definecolor{uvblue}{HTML}{174F91}
\definecolor{irred}{HTML}{A1232F}
\definecolor{inkgray}{HTML}{525A64}
\newcommand{\smallhead}[1]{{\sffamily\bfseries\color{inkgray}\footnotesize #1}}
\def\cardSMsp{1.8pt}
\newif\ifshortmap
\newcommand{\compactmap}[3]{\begin{tabular}{@{}c@{}}
 \textcolor{uvblue}{\sffamily\bfseries UV\enspace$\mathcal N=1$\quad$#1\times\U(1)_t$}\\[1pt]
 $\downarrow$\\[1pt]
 $#2$\\[1pt]$\downarrow$\\[1pt]
 \textcolor{irred}{\sffamily\bfseries IR\enspace$\mathcal N=2$\quad$#3$}
 \end{tabular}}
\newcommand{\symmap}[3]{\begin{tabular}{@{}c@{}}
 {\sffamily\bfseries\color{uvblue}UV}\quad\textcolor{uvblue}{$\mathcal N=1$}\\[1pt]
 \textcolor{uvblue}{$\begin{gathered}#1\times\U(1)_t\end{gathered}$}\\[\cardSMsp]
 $\downarrow$\\[\cardSMsp]
 \if\relax\detokenize{#2}\relax\else
 $#2$\\[\cardSMsp]$\downarrow$\\[\cardSMsp]\fi
 {\sffamily\bfseries\color{irred}IR}\quad\textcolor{irred}{$\mathcal N=2$}\\[1pt]
 \textcolor{irred}{$#3$}
 \end{tabular}}
\newsavebox{\magneticbox}
\newcommand{\cardclassS}{}
\newif\ifcardswap
\cardswaptrue
\def\cardEW{.47}
\def\cardWW{.235}
\def\cardBRhead{Deformations}
\def\cardQH{4.6cm}
\def\cardMQname{3d mirror}
\def\cardMQS{1.15}\def\cardMQgap{3pt}\def\cardgap{3pt}
\def\cardQdrop{0pt}
\def\cardWlift{0pt}
\newcommand{\flankquiver}[3]{%
 \def\cardgap{#1}\def\cardWlift{#2}\def\cardQH{#3}%
 \def\cardCRW{.385}\def\cardBRW{.35}}
\def\cardBRW{.36}\def\cardCRW{.62}
\newlength{\cardfull}
\newcommand{\card}[9]{%
 \par\vspace{3pt}\noindent\begin{minipage}{\linewidth}
 \setlength{\cardfull}{\linewidth}%
 \refstepcounter{figure}\label{#1}%
 {\color{black!55}\hrule height .35pt}\vspace{1.5pt}
 \if\relax\detokenize{#6}\relax\def\electricwidth{.43}\else\def\electricwidth{.415}\fi
 \ifx\cardEW\empty\else\let\electricwidth\cardEW\fi
 \noindent\begin{minipage}[t]{\dimexpr\cardfull-.265\cardfull-4pt\relax}\vspace{0pt}
 {\sffamily\small\bfseries FIG.~\thefigure.\enspace #2}\par\vspace{2pt}
 \ifcardswap
 \noindent\raisebox{\cardWlift}{\begin{minipage}[c]{\cardWW\cardfull}\raggedright\normalsize
 \(\displaystyle #4\)
 \end{minipage}}\hfill
 \begin{minipage}[c]{\electricwidth\cardfull}\centering
 \raisebox{0pt}[\height][\dimexpr\depth-\cardQdrop\relax]{\adjustbox{width=.99\linewidth,max totalheight=\cardQH}{#3}}
 \end{minipage}%
 \else
 \noindent\begin{minipage}[c]{\electricwidth\cardfull}\centering
 \raisebox{0pt}[\height][\dimexpr\depth-\cardQdrop\relax]{\adjustbox{width=.99\linewidth,max totalheight=\cardQH}{#3}}
 \end{minipage}\hfill
 \begin{minipage}[c]{\cardWW\cardfull}\raggedright\normalsize
 \(\displaystyle #4\)
 \end{minipage}%
 \fi
 \end{minipage}\hfill
 \begin{minipage}[t]{.265\cardfull}\vspace{0pt}\centering\small
 \ifshortmap\compactmap{#5}{#6}{#7}\else\symmap{#5}{#6}{#7}\fi\par\vspace{\cardMQgap}
 \smallhead{\cardMQname}\par\vspace{2pt}
 \sbox{\magneticbox}{\scalebox{\cardMQS}{#8}}%
 \ifdim\wd\magneticbox>\linewidth
   \resizebox{\linewidth}{!}{\usebox{\magneticbox}}%
 \else
   \usebox{\magneticbox}%
 \fi
 \end{minipage}
 \par\vspace{\cardgap}\noindent
 \begin{minipage}[b]{\cardCRW\cardfull}\raggedright
 \smallhead{Chiral-ring generators}\par\vspace{1pt}%
 {\small\raggedright #9\par}
 \end{minipage}\hfill
 \begin{minipage}[b]{\cardBRW\cardfull}\raggedleft
 \smallhead{\cardBRhead}\par\vspace{1pt}
 {\footnotesize\raggedleft \cardclassS\par}
 \end{minipage}
 \par\vspace{2pt}{\color{black!35}\hrule height .3pt}
 \end{minipage}\par\vspace{3pt}%
 \def\cardBRW{.36}\def\cardCRW{.62}\def\cardMQS{1.15}\def\cardMQgap{3pt}\def\cardSMsp{1.8pt}\def\cardgap{3pt}\def\cardQH{4.6cm}\def\cardQdrop{0pt}%
 \def\cardWlift{0pt}\def\cardEW{.47}\def\cardWW{.235}\def\cardMQname{3d mirror}\shortmapfalse}
\newcommand{\magEsix}{\magstar{3}{2,1}{2,1}{2,1}}
\newcommand{\mesonrow}[2]{$#1$ & Mesons $(Q\widehat{\Phi})(Q\widehat{\Phi}),\,(Q\widehat{\Phi})S,\,SS$ & $#2$\\}
\newcommand{\spinbreak}{Q_d^2}
\newcommand{\figEight}{\def\cardBRW{.335}\def\cardCRW{.645}%
 \renewcommand{\cardclassS}{$\delta W=K^7{}_7-K^8{}_8$\ \ $\to$\ \ $E_7$ MN\\[1pt]
  $\delta W=K^8{}_8$\ \ $\to$\ \ $\mathcal N=2$ $\SU(2)$ with 7 flavors\\[1pt]
  where $K^i{}_j=(Q^i\widehat{\Phi})S_j$}\card{fig:e8}
 {$E_8$ Minahan--Nemeschansky, from 5d $\SU(2)$ with seven flavors on $S^1$}
 {\EQ{2}}{\wehigh}
 {\SU(8)\times\U(1)_O\\[-2pt]{}\times\SU(2)_{\rm fake}}
 {\mathfrak{so}(16)_{12}}{(E_8)_{12}}
 {\magstar{6}{5,4,3,2,1}{3}{4,2}}
 {\begin{tabular}{@{}l@{\hspace{5pt}}l@{\hspace{5pt}}l@{}}
 \multicolumn{2}{@{}l}{Higgs, $\Delta=2$:\ $\mathbf{248}_{\mathfrak e_8}=\mathbf{120}_{\mathfrak{so}(16)}\oplus\mathbf{128}_{\mathfrak{so}(16)}$} & $\mathfrak{su}(8)$ irreps, subscript $q_O$\\
 \mesonrow{\mathbf{120}_{\mathfrak{so}(16)}}{\mathbf{28}_{2},\ (\mathbf{63}\oplus\mathbf1)_0,\ \overline{\mathbf{28}}_{-2}}
 $\mathbf{128}_{\mathfrak{so}(16)}$ & Baryons $\epsilon_c A^3Q,\,\epsilon_c A^2Q^3,\,\epsilon_c AQ^5,\,\epsilon_c Q^7$ & $\mathbf8_{-3},\ \mathbf{56}_{-1},\ \overline{\mathbf{56}}_{1},\ \overline{\mathbf8}_{3}$\\
 \end{tabular}\par
 Coulomb, $\Delta=6$\quad $\epsilon_c DC^2(\Phi\Phi)^2$.}}
\newcommand{\figSeven}{\def\cardBRW{.265}\def\cardCRW{.715}\def\cardQH{4.3cm}%
 \renewcommand{\cardclassS}{$\delta W=\tr K$\ \ $\to$\ \ $E_6$ MN\\[1pt]
  $\delta W=P_6+\epsilon_cA^2Q^{i=6}$\\ $\to$\ \ $\mathcal N=2$ $\SU(2)$ with 6 flavors\\[1pt]
  where $K^i{}_j=(Q^i\widehat{\Phi})S_j$}\card{fig:e7}
 {$E_7$ Minahan--Nemeschansky, from 5d $\SU(2)$ with six flavors on $S^1$}
 {\EQ{1}}{\wemid}
 {\SU(6)\times\U(1)_O\times\U(1)_I\\[-2pt]{}\times\SU(2)_{\rm fake}}
 {\mathfrak{so}(12)_8\oplus\mathfrak{su}(2)_{I,8}}{(E_7)_8}
 {\magstar{4}{3,2,1}{2}{3,2,1}}
 {\begin{tabular}{@{}l@{\hspace{5pt}}l@{\hspace{5pt}}l@{}}
 \multicolumn{2}{@{}l}{Higgs, $\Delta=2$:\ $\mathbf{133}_{\mathfrak e_7}=\mathbf{66}_{\mathfrak{so}(12)}\oplus\mathbf3_{\mathfrak{su}(2)_I}\oplus\mathbf{32}_{\mathfrak{so}(12)}\otimes\mathbf2_{\mathfrak{su}(2)_I}$} & $\mathfrak{su}(6)$ irreps, subscript $q_O$\\
 \mesonrow{\mathbf{66}_{\mathfrak{so}(12)}}{\mathbf{15}_{2},\ (\mathbf{35}\oplus\mathbf1)_0,\ \overline{\mathbf{15}}_{-2}}
 $\mathbf3_{\mathfrak{su}(2)_I}$ & Flippers $M_+,\,M_0,\,M_-$ & $\mathbf1_0,\ \mathbf1_0,\ \mathbf1_0$\\
 $\mathbf{32}_{\mathfrak{so}(12)}$, $I=-1$ & Baryons $\epsilon_c A^2Q,\,\epsilon_c AQ^3,\,\epsilon_c Q^5$ & $\mathbf6_{-2},\ \mathbf{20}_0,\ \overline{\mathbf6}_{2}$\\
 $\mathbf{32}_{\mathfrak{so}(12)}$, $I=+1$ & Baryons $\epsilon_c AQ\spinbreak,\,\epsilon_c Q^3\spinbreak$; flipper $P$ & $\mathbf6_{-2},\ \mathbf{20}_0,\ \overline{\mathbf6}_{2}$\\
 \end{tabular}\par
 Coulomb, $\Delta=4$\quad $\epsilon_c DC^2(\Phi\Phi)$.}}
\newcommand{\figSevenB}{\def\cardBRW{.36}\def\cardCRW{.62}%
 \renewcommand{\cardclassS}{$\delta W=Q_L^7\widehat{\Phi}Q_{R,7}$\ \ $\to$\ \ $E_6$ MN\\[1pt]
  $\delta W=P_{L,7}+P_R^7$\ \ $\to$\ \ $\mathcal N=2$ $\SU(2)$ with 6 flavors}\card{fig:e7b}
 {$E_7$ Minahan--Nemeschansky: a two-node Lagrangian}
 {\TwoE}{\wtwo}
 {\U(7)}
 {\mathfrak{su}(8)_8}{(E_7)_8}
 {\magstar{4}{3,2,1}{2}{3,2,1}}
 {\begin{tabular}{@{}l@{\hspace{5pt}}l@{\hspace{5pt}}l@{}}
 \multicolumn{2}{@{}l}{Higgs, $\Delta=2$:\ $\mathbf{133}_{\mathfrak e_7}=\mathbf{63}_{\mathfrak{su}(8)}\oplus\mathbf{70}_{\mathfrak{su}(8)}$} & $\mathfrak{su}(7)$ irreps, subscript $G$\\
 $\mathbf{63}_{\mathfrak{su}(8)}$ & Mesons $Q_L\widehat{\Phi}Q_R$; flippers $P_L,\,P_R$ & $(\mathbf{48}\oplus\mathbf1)_0,\ \overline{\mathbf7}_{-6},\ \mathbf7_{6}$\\
 $\mathbf{70}_{\mathfrak{su}(8)}$ & Antibaryons $\epsilon_LQ_L^3,\,\epsilon_RQ_R^3$ & $\mathbf{35}_{-3},\ \overline{\mathbf{35}}_{3}$\\
 \end{tabular}\par
 Coulomb, $\Delta=4$\quad $\epsilon_L\epsilon_R\,C_LC_R\Phi^2$.}}
\newlength{\widthofHiggs}
\newcommand{\figSixB}{\flankquiver{-32pt}{20pt}{4.25cm}%
 \shortmaptrue\def\cardMQS{1.02}\def\cardMQgap{1pt}%
 \renewcommand{\cardclassS}{$\delta W=\mu_1+\mu_2$\ \ $\to$\ \ $\mathcal N=2$ $\SU(2)$ with 4 flavors\\[1pt]
  $\delta W=\mu_1$\ \ $\to$\ \ $\mathcal N=2$ $\SO(2)$ with 3 vectors\\[1pt]
  (i.e., $\U(1)$ with 6 flavors), where $\mu_i=Q_i^{\tens}SQ_{\bar\imath}$}\card{fig:e6b}
 {$E_6$ Minahan--Nemeschansky: a single-node Lagrangian from the twisted series}
 {\TQ{2}{5}{8}}{\wthigh}
 {\Sp(8)}{\Sp(8)_6}{(E_6)_6}
 {\magEsix}
 {Higgs, $\Delta=2$\quad $Q^{\tens}SQ$ and $\epsilon_cQ^4Q_{\star+}$\par
  \settowidth{\widthofHiggs}{Higgs, $\Delta=2$\quad}\hspace*{\widthofHiggs}in $\mathbf{78}_{\mathfrak e_6}=\mathbf{36}_{\mathfrak{usp}(8)}\oplus\mathbf{42}_{\mathfrak{usp}(8)}$.\par
  Coulomb, $\Delta=3$\quad $\epsilon_cA^2(SQ_{\star+})$.}}
\newcommand{\figSix}{\def\cardBRW{.265}\def\cardCRW{.715}%
 \renewcommand{\cardclassS}{$\delta W=m$\\ $\to$\ \ $\mathcal N=2$ $\SU(2)$ with 5 flavors}\card{fig:e6}
 {$E_6$ Minahan--Nemeschansky, from 5d $\SU(2)$ with five flavors on $S^1$ \cite{GHLS}}
 {\EQ{0}}{\welow}
 {\SU(5)\times\U(1)_O\\[-2pt]{}\times\U(1)_z}
 {\mathrm{Spin}(10)_6\times\U(1)_{z,16}}{(E_6)_6}
 {\magEsix}
 {\begin{tabular}{@{}l@{\hspace{5pt}}l@{\hspace{5pt}}l@{}}
 \multicolumn{2}{@{}l}{Higgs, $\Delta=2$:\ $\mathbf{78}_{\mathfrak e_6}=\mathbf{45}_{\mathfrak{so}(10)}\oplus\mathbf1\oplus\mathbf{16}_{\mathfrak{so}(10)}\oplus\overline{\mathbf{16}}_{\mathfrak{so}(10)}$} & $\mathfrak{su}(5)$ irreps, subscript $q_O$\\
 $\mathbf{45}_{\mathfrak{so}(10)}\oplus\mathbf1$ & Mesons $(Q\widehat{\Phi})(Q\widehat{\Phi}),\,(Q\widehat{\Phi})S,\,SS$; $m$ & $\mathbf{10}_{2},\ (\mathbf{24}\oplus\mathbf1)_0,\ \overline{\mathbf{10}}_{-2},\ \mathbf1_0$\\
 $\mathbf{16}_{\mathfrak{so}(10)}$, $z{=}1$ & Baryons $\epsilon_c AQ,\,\epsilon_c Q^3$; flipper $P_d$ & $\mathbf5_{-3/2},\ \overline{\mathbf{10}}_{1/2},\ \mathbf1_{5/2}$\\
 $\overline{\mathbf{16}}_{\mathfrak{so}(10)}$, $z{=}{-}1$ & Baryons $\epsilon_c AQ_d,\,\epsilon_c Q^2Q_d$; flipper $P$ & $\mathbf1_{-5/2},\ \mathbf{10}_{-1/2},\ \overline{\mathbf5}_{3/2}$\\
 \end{tabular}\par
 Coulomb, $\Delta=3$\quad $\epsilon_c D(\Phi\Phi)$.}}
\newcommand{\figCfive}{\flankquiver{-45pt}{22pt}{4.6cm}%
 \renewcommand{\cardclassS}{$\delta W=\mu_1+\mu_2$\ \ $\to$\ \ $C_3\times A_1$\\[1pt]
  $\delta W=\mu_1$\ \ $\to$\ \ $\mathcal N=2$ $\SO(3)$ with 4 vectors\\[1pt]
  where $\mu_i=Q_i^{\tens}SQ_{\bar\imath}$}\def\cardMQname{Magnetic quiver}\card{fig:c5}
 {$C_5$, from 5d $\SU(3)_0$ with eight flavors on $S^1$, twisted by charge conjugation}
 {\TQ{2}{6}{10}}{\wthigh}
 {\Sp(10)}{}{\Sp(10)_7}
 {\magchain{1,2,3,4,5,2}{5}{9}}
 {Higgs, $\Delta=2$\quad $Q^{\tens}SQ$ in $\mathbf{55}_{\mathfrak{usp}(10)}$.\par
  Higgs, $\Delta=3$\quad $\epsilon_c Q^5Q_{\star+}$ in $\mathbf{132}_{\mathfrak{usp}(10)}$.\par
  Coulomb, $\Delta=6$\quad $\epsilon_c\epsilon_c(SQ_{\star+})^2SA^4$.}}
\newcommand{\figCthree}{\flankquiver{-40pt}{20pt}{4.05cm}%
 \def\cardEW{.38}\def\cardWW{.33}\def\cardCRW{.409}%
 \renewcommand{\cardclassS}{$\delta W=-P^1+Q_1^{\tens}SQ_{\star0}$\ \ $\to$\ \ $C_2\times\U(1)$\\[1pt]
  $\delta W=P_{\star0}$\ \ $\to$\ \ $\mathcal N=2$ $\SO(3)$ with 3 vectors\\[1pt]
  where $P^1$ flips $CQ_1$}\def\cardMQname{Magnetic quiver}\card{fig:c3}
 {$C_3\times A_1$, from 5d $\SU(3)_0$ with six flavors on $S^1$, twisted by charge conjugation}
 {\TQ{1}{4}{6}}{\wtmid}
 {\Sp(6)\times\SO(3)_I}{}{\Sp(6)_5\times\SO(3)_8}
 {\magchain{1,2,3,2,1}{3}{5}}
 {Higgs, $\Delta=2$\quad $Q^{\tens}SQ,\ P_{\star u}$ in $\mathbf{21}_{\mathfrak{usp}(6)}\oplus\mathbf3_{\mathfrak{so}(3)_I}$.\par
  Higgs, $\Delta=3$\quad $\epsilon_c Q^3Q_\star^u$ in $\mathbf{14}'_{\mathfrak{usp}(6)}\otimes\mathbf3_{\mathfrak{so}(3)_I}$.\par
  Coulomb, $\Delta=4$\quad $\epsilon_c\epsilon_cC^2SA^2$.}}
\newcommand{\figCtwo}{\def\cardMQS{.95}\def\cardMQgap{2pt}\def\cardSMsp{1pt}\def\cardgap{-14pt}%
 \renewcommand{\cardclassS}{$\delta W=\phi$\ \ $\to$\ \ $\mathcal N=2$ $\SO(3)$ with 2 vectors}\def\cardMQname{Magnetic quiver}\card{fig:c2}
 {$C_2\times\SO(2)_I$ Argyres--Wittig, from 5d $\SU(3)_0$ with four flavors on $S^1$, twisted by charge conjugation \cite{GHLS}}
 {\TQ{0}{3}{4}}{\wtlow}
 {\Sp(4)\times\SO(2)_I}{}{\Sp(4)_4\times\SO(2)_{I,4}}
 {\magaw}
 {Higgs, $\Delta=2$\quad $Q^{\tens}SQ,\phi$ in $\mathbf{10}_{\mathfrak{usp}(4)}\oplus\mathbf1_{\mathfrak{so}(2)_I}$.\par
  Higgs, $\Delta=3$\quad $\mathcal B^u_{ij}=\epsilon^{abc} Q_{ai}Q_{bj}Q^u_{\star c}$ in $\mathbf5_{\mathfrak{usp}(4)}\otimes\mathbf2_{\mathfrak{so}(2)_I}$, with $J^{ij}\mathcal B^u_{ij}=0$.\par
  Coulomb, $\Delta=3$\quad $\epsilon_c\epsilon_cSA^2$.}}

\hypersetup{pdftitle={Lagrangians for the E8 Minahan-Nemeschansky and other rank-one N=2 SCFTs},pdfauthor={Sergio Benvenuti}}
\newcommand{\lettersection}[1]{\par\smallskip\phantomsection
  \addcontentsline{toc}{section}{#1}\noindent\textbf{#1.}\enspace\ignorespaces}
\begin{document}
\title{\texorpdfstring{\papertitle}{Lagrangians for the E8 Minahan-Nemeschansky and other rank-one N=2 SCFTs}}
\author{Sergio Benvenuti}
\email{benve79@gmail.com}
\affiliation{INFN, Sezione di Trieste, Via Valerio 2, 34127 Trieste, Italy}
\begin{abstract}
The rank-one $E_8$ Minahan--Nemeschansky theory is an isolated four-dimensional $\mathcal N=2$ superconformal field theory with no known Lagrangian. We propose an $\mathcal N=1$ gauge theory that flows to it, with supersymmetry enhanced in the infrared. Only an $\SU(8)\times\U(1)$ subgroup of $E_8$ is visible in the Lagrangian. Mesons and baryons combine into the adjoint $\mathbf{248}$, and the superconformal index reproduces the relations defining the Higgs branch. A similar construction gives Lagrangians for the $E_7$ theory and for the rank-one theories with $\Sp(10)$ and $\Sp(6)\times\SU(2)$ flavor symmetry, and a new one for $E_6$.
\end{abstract}
\maketitle
\lettersection{Introduction}
Four-dimensional $\mathcal N=2$ superconformal field theories (SCFTs) without an $\mathcal N=2$ Lagrangian are the rule rather than the exception. The rank-one Minahan--Nemeschansky (MN) theories with $E_6$, $E_7$ and $E_8$ flavor symmetry \cite{MN6,MN78} are the classic examples. They have a one-dimensional Coulomb branch, no marginal coupling, and a Higgs branch equal to the moduli space of one instanton of the exceptional group. A fruitful way around the missing $\mathcal N=2$ Lagrangian is an $\mathcal N=1$ gauge theory that flows to the $\mathcal N=2$ SCFT, with supersymmetry enhanced at the fixed point \cite{MS1,MS2}. Such a Lagrangian gives the full superconformal index, with all flavor fugacities. It also allows us to study dynamical questions about the SCFT with the well-known results on the infrared dynamics of theories with four supercharges, for example dualities and deconfinement, and to study the dynamics and the partition functions after dimensional reduction.

\begin{figure*}[t]
\figEight
\end{figure*}
In this Letter we propose such a Lagrangian for the $E_8$ theory (Fig.~\ref{fig:e8}). The quiver has three gauge nodes and a manifest $\SU(8)\times\U(1)$ subgroup of $E_8$. We explain how the other generators of $E_8$ arise from mesons and baryons, test the proposal with the superconformal index, and identify a candidate for the second supercurrent. The same ideas give Lagrangians for the $E_7$ theory (Fig.~\ref{fig:e7}) and for the rank-one SCFTs with $\mathfrak{usp}(10)_7$ and $\mathfrak{usp}(6)_5\times\mathfrak{su}(2)_8$ flavor symmetry (Figs.~\ref{fig:c5} and~\ref{fig:c3}), which we call $C_5$ and $C_3\times A_1$; the subscripts are the flavor levels. We also give a second Lagrangian for $E_7$, with gauge group $\SU(3)\times\SU(3)$ (Fig.~\ref{fig:e7b}), and a new Lagrangian for $E_6$, with a single $\SU(5)$ gauge group (Fig.~\ref{fig:e6b}). We illustrate both points: Seiberg dualities take a mass deformation of the $E_7$ quiver to $\mathcal N=2$ $\SU(2)$ with six flavors, and the circle reductions for $E_8$, $E_7$ and $E_6$ reproduce the $S^3$ partition functions of the three-dimensional mirrors. Table~\ref{tab:data} lists the six Lagrangians. The companion paper \cite{companion} extends them to families of arbitrary rank.

Such $\mathcal N=1$ Lagrangians are known for many Argyres--Douglas theories \cite{MS1,MS2,AMSnonprincipal,ASS,BG,BGstab,BGseq,ChoSong,LRSW}, for the $E_6$ MN theory \cite{oldE6,GHLS}, for the $R_{2,k}$ theories of Garc\'ia Etxebarria, Heidenreich, Lotito and Sorout (GHLS) \cite{GHLS}, whose quivers build on the orientifold theories of Ref.~\cite{qSO}, and for the rank-one $\mathcal N=3$ $\mathbb Z_3$ S-fold \cite{Jiang}, following an earlier construction on its conformal manifold \cite{ZN3}. A different construction gauges an $\SU(2)$ flavor symmetry that emerges only at strong coupling. It reaches $E_6$ and $E_7$ \cite{GRW,oldE7} and gives a candidate for the frozen $IV^*_{Q=1}$ theory \cite{Jiang}. Infrared enhancement of the global symmetry of $\mathcal N=1$ gauge theories, including to exceptional groups, is also well established \cite{DG,RZE8,RSZ1,RSZ2}. To our knowledge, no $\mathcal N=1$ Lagrangian was available for the $E_8$ theory. The closest earlier result is an $\mathcal N=1$ conformal gauge theory whose conformal manifold contains the $E_8$ theory with a gauged $\Sp(4)$ subgroup of its flavor symmetry \cite{RZgauged}. With the Lagrangians of this Letter, thirteen of the seventeen interacting rank-one $\mathcal N=2$ SCFTs listed in Table~1 of Ref.~\cite{MQ} have a proposed $\mathcal N=1$ Lagrangian, counting the candidate for the frozen $IV^*_{Q=1}$ theory. The remaining four are the $\Delta=6$ theories with flavor algebras $A_3$ and $A_2$, the $\Delta=4$ theory with $A_1\oplus\mathfrak u(1)$, and the $\mathcal N=3$ $\mathbb Z_4$ S-fold.

\lettersection{The \texorpdfstring{$E_8$}{E8} Lagrangian}
Figure~\ref{fig:e8} shows the quiver and its superpotential $W$. Double circles are $\SU$ gauge groups, green circles are $\Sp$ gauge groups, and boxes are flavor groups or multiplicity spaces; the number inside a node is the dimension of its defining representation. Each arrow is a chiral multiplet, a loop on a gauge node is a two-index tensor, and gauge singlets are drawn in green, either between boxes or as loops on a box. The dark-blue number next to each field is its superconformal R-charge $\rsc=(r+4I_3)/3$, where $r$ and $I_3$ are the Cartan generators of the $\U(1)_r\times\SU(2)_R$ symmetry of the infrared $\mathcal N=2$ SCFT. In the $\mathcal N=1$ Lagrangian the combination $F_t=I_3-r/2$ generates a flavor symmetry, $\U(1)_t$, which can mix with the R-symmetry, so $\rsc$ is fixed by $a$-maximization \cite{IW}. The figure also shows how the symmetries of the Lagrangian (blue) embed in those of the SCFT (red), and lists the gauge invariants that generate the chiral ring. We also display the 3d $\mathcal N=4$ mirror \cite{IS96,BTX}, whose Coulomb branch is the Higgs branch of the SCFT. Appendix~\ref{app:charges} gives our conventions and the charges of all the elementary fields, and Appendix~\ref{app:anomalies} the 't~Hooft anomalies.

Only $\mathfrak{su}(8)\oplus\mathfrak u(1)_O$ of the subalgebra $\mathfrak{so}(16)\subset\mathfrak e_8$ is manifest. How do the other generators arise? The products $Q\widehat{\Phi}$ and the fields $S$ give sixteen fundamentals of $\Sp(4)$. As in the orientifold theories of Ref.~\cite{qSO}, their invariant bilinears $(Q\widehat{\Phi})(Q\widehat{\Phi})$, $(Q\widehat{\Phi})S$ and $SS$ are antisymmetric in the sixteen flavor indices and fill the adjoint $\mathbf{120}$ of $\mathfrak{so}(16)$. The baryons of the $\SU(7)$ node, $\epsilon_cA^3Q$, $\epsilon_cA^2Q^3$, $\epsilon_cAQ^5$ and $\epsilon_cQ^7$, with $\epsilon_c$ its epsilon tensor, also have $\rsc=\tfrac43$, that is dimension two, and they fill the spinor $\mathbf{128}$. Together they give the moment maps in the $\mathbf{248}$ of $\mathfrak e_8$ (bottom of Fig.~\ref{fig:e8}). The Coulomb branch generator, $\epsilon_cDC^2(\Phi\Phi)^2$ with $\Delta=6$, is also a baryon. The other singlets are flippers: they couple linearly to gauge invariants with R-charge below the unitarity bound and remove them from the chiral ring. For instance, $QD$ and $QC$ have $\rsc=-\tfrac23$ and $\tfrac13$, and they are removed by $P$ and $R$.

\lettersection{Tests of the \texorpdfstring{$E_8$}{E8} Lagrangian}
The 't~Hooft anomalies of the elementary fields reproduce the central charges $a$ and $c$ of the $E_8$ theory \cite{ALLM} and the level of its flavor symmetry (Table~\ref{tab:data}). The superconformal index, computed directly from the gauge integral of Fig.~\ref{fig:e8} (Appendix~\ref{app:index}), gives finer tests. Its Higgs limit counts the operators of the Higgs branch, with a variable $\tau$ that keeps track of their dimension. With all eight flavor fugacities kept, we find
\begin{equation}
  1+\chi_{\mathbf{248}}\tau^2+\chi_{\mathbf{27000}}\tau^4+O(\tau^5).
  \label{eq:hl}
\end{equation}
Since $\mathrm{Sym}^2\mathbf{248}=\mathbf1\oplus\mathbf{3875}\oplus\mathbf{27000}$, exactly the $\mathbf1$ and the $\mathbf{3875}$ are removed: these are the quadratic Joseph relations that define the minimal nilpotent orbit of $E_8$, the Higgs branch of the $E_8$ theory \cite{OneInst}. Beyond the Higgs limit, the full index agrees, to the order we computed, with the index of the $E_8$ SCFT, which can be reconstructed from S-dualities in which a subgroup of $E_8$ is gauged \cite{AW} (Appendix~\ref{app:full}). The Schur limit, $1+248q+27249q^2+\cdots$, agrees with the Schur index of the SCFT \cite{MLDE} through $q^8$ \cite{companion}. The Coulomb limit gives $1+\eta^6$ through $\Delta=6$, with $\eta$ of weight one. This is the contribution of a single generator of dimension six.

\topic{The first holographic correction} Imamura and Murayama \cite{IM} computed the index from the gravity dual, including singly wrapped D3-branes. Their Table~4 leaves the $E_8$ correction open. At order $q_{\rm IM}^5u_z^{-1}$ they showed that the spin-two character of $\SU(2)_F$ must cancel. The gauge integral of Fig.~\ref{fig:e8} fixes the singlet as well. The correction is $-1-\chi^F_4$, as for $E_6$ and $E_7$ (Appendix~\ref{app:full}).

\topic{The fake SU(2)} Figure~\ref{fig:e8} has one more flavor symmetry, $\SU(2)_{\rm fake}$, which rotates $C$, $C_d$, $R$ and $R_d$. It cannot act on the infrared SCFT, since $\SU(8)\times\U(1)_O$ already has the rank of $E_8$. Consistently, the anomaly $\Tr(\rsc T_{\rm fake}^2)$ vanishes, so the flavor central charge of $\SU(2)_{\rm fake}$ is zero. The central charge is the normalization of a current two-point function, so in a unitary SCFT this forces the symmetry to act trivially. The index agrees: all the terms charged under $\SU(2)_{\rm fake}$ cancel to the orders we computed (Appendices~\ref{sec:schur} and~\ref{app:full}).

\begin{figure*}[t]
\figSeven
\end{figure*}
\lettersection{The second supersymmetry}
If supersymmetry is enhanced, the infrared theory has a second supercurrent. The Lagrangian of Fig.~\ref{fig:e8} contains a natural candidate for the bottom component of its multiplet,
\begin{equation}
  K_\alpha=\sum_i (Q_i\widehat{\Phi})\,\nabla_\alpha S_i-\bar\Phi\,\widehat{\Phi}\,\mathcal W^{\Sp}_\alpha ,
  \label{eq:Korth}
\end{equation}
where $\nabla_\alpha$ is the gauge-covariant spinor derivative and $\mathcal W^{\Sp}_\alpha$ is the field strength of the symplectic node. It is a singlet of the gauge and manifest flavor groups with $(r,2I_3)=(-1,1)$, that is $\rsc=\tfrac13$ and $F_t=1$. By the equation of motion of $\Phi$ it obeys $\bar D^2K_\alpha=0$ (Appendix~\ref{sec:supercurrent}). At $\rsc=\tfrac13$ this shortening gives $\Delta=\tfrac52$ and saturates the second unitarity bound as well, so a nonvanishing primary of this type contains a conserved current of spin $\tfrac32$ \cite{Evtikhiev}. The index of Fig.~\ref{fig:e8} contains the contribution of this multiplet, with coefficient one and neutral under $E_8$. The same operator exists in Fig.~\ref{fig:e7} and in the GHLS quiver for $E_6$, and Appendix~\ref{sec:supercurrent} gives its analogs for the other quivers.

Enhancement has a second consequence. Each Coulomb branch generator has $\mathcal N=2$ superpartners, one of which is a chiral scalar. In the Lagrangian it is a holomorphic gauge-invariant operator, but it has zero expectation value in every vacuum, as in the Lagrangians for Argyres--Douglas theories \cite{BGstab,BGseq,BG}. The companion paper \cite{companion} identifies these operators in the Lagrangians of this Letter.

\lettersection{Where the quivers come from}
Two series of five-dimensional fixed points give the SCFTs we study. Reducing the UV completions of $\SU(2)$ with seven, six and five flavors on a circle gives the $E_8$, $E_7$ and $E_6$ MN theories \cite{BBT,OTZ,FHMZ}. Reducing those of $\SU(3)_0$ with eight, six and four flavors with a charge-conjugation twist \cite{Zafrir,OTZ} gives $C_5$, $C_3\times A_1$ and the Argyres--Wittig theory $C_2\times\U(1)$ \cite{AW}. Both series descend from minimal D-type conformal matter on a torus \cite{DVX}. The second requires a twist \cite{OTZ,MQ,companion}.

Integrating out 5d flavors relates successive theories in each series \cite{SWflows}. A different mass, for the 5d instanton symmetry, leads to infrared-free $\mathcal N=2$ gauge theories \cite{MZ,TWZ}. These are $\SU(2)$ with seven, six and five flavors and $\SO(3)$ with four, three and two vector hypermultiplets, respectively. In $E_7$ and $C_3\times A_1$ the instanton symmetry is the Cartan of $\SU(2)_I\subset E_7$ and of $A_1=\SO(3)_I$. The lower right corner of each figure gives the proposed deformations $\delta W$, with unit coefficients.

\begin{figure*}[t]
\figSevenB
\end{figure*}
\begin{figure*}[t]
\figCfive
\end{figure*}
The quiver of Fig.~\ref{fig:e7} was inspired by the GHLS quiver for $E_6$ and by the $\mathcal N=1$ $\SU(2)$ gauge theory with $6+2$ doublets and gauge singlets of Razamat, Sela and Zafrir, whose flavor symmetry enhances to $E_6\times\U(1)$ \cite{RSZ1}. We first constructed families of arbitrary rank, presented in the companion paper \cite{companion}. The Lagrangians of Figs.~\ref{fig:e8} and~\ref{fig:c5} come from the rank-two members of the families of Figs.~\ref{fig:e7} and~\ref{fig:c3}, which have the same gauge groups: a nilpotent vev for the moment map of their instanton symmetry, $\SU(2)_I$ or $\SO(3)_I$, lowers the Coulomb rank by one and gives the $E_8$ and $C_5$ theories (Appendix~\ref{app:charges}). Figures~\ref{fig:e7b} and~\ref{fig:e6b} are the rank-one members of two other families: two-node quivers with gauge group $\SU(n+2)\times\SU(n+2)$, the first of which was found by a computer search for $\mathcal N=1$ gauge theories with supersymmetry enhancement, and single-node quivers with gauge group $\SU(2n+3)$ \cite{companion}.

\lettersection{Two Lagrangians for \texorpdfstring{$E_7$}{E7}}
Figure~\ref{fig:e7} shares a common core with Fig.~\ref{fig:e8} and with the GHLS quiver for $E_6$ (Fig.~\ref{fig:e6} in Appendix~\ref{app:ghls}): a unitary node with an antisymmetric tensor $A$, a symplectic node connected to it by the bifundamentals $\Phi$ and $\widehat{\Phi}$, and $N=8,6,5$ flavors $Q$ and $S$ attached to the two nodes. In all three the mesons complete the adjoint of $\mathfrak{so}(2N)$ and the baryons of the unitary node fill its spinor. In Fig.~\ref{fig:e7} some components of the spinor are flippers, and the triplet of flippers $M_\pm$, $M_0$ is the moment map of $\SU(2)_I$, of which only the Cartan $\U(1)_I$ is manifest. The Coulomb branch generator is $\epsilon_cDC^2(\Phi\Phi)$, with $\Delta=4$. The index agrees, to the orders we computed, with the index of the $E_7$ SCFT, reconstructed in the same way \cite{oldE7,AW} (Appendix~\ref{app:full}). The symmetry $\SU(2)_{\rm fake}$ is present here too, and it decouples in the same way: the rank of $E_7$ is saturated by $\SU(6)\times\U(1)_O\times\U(1)_I$.

\topic{Flow to $\SU(2)$ with six flavors} A test of a different kind is dynamical. The mass for the Cartan of $\SU(2)_I$ deforms $E_7$ to the infrared-free $\mathcal N=2$ $\SU(2)$ gauge theory with six flavors. Starting from Fig.~\ref{fig:e7}, we follow this deformation through a Higgsing, two Seiberg dualities and a quantum-deformed moduli space, and obtain precisely $\mathcal N=2$ $\SU(2)$ with six flavors. Sequences of dualities and deconfinements of this kind are a well-developed tool in four-dimensional $\mathcal N=1$ gauge theories \cite{Berkooz,BBS,BBconf,BHPS,BBseq,BB24,AMM,BCPS,BCP,AGMZ}. The vev that identifies the last two gauge nodes gives a mass to every $\SU(2)_{\rm fake}$ doublet (Appendix~\ref{sec:e7flow}). The derivation uses the enhancement to $E_7$ only once, to choose a convenient representative of the mass deformation.

\topic{A two-node Lagrangian} Figure~\ref{fig:e7b} is a second Lagrangian for $E_7$, with only $\U(7)\times\U(1)_t$ manifest. The $\mathbf{63}$ of $\mathfrak{su}(8)$ consists of the mesons $Q_L\widehat{\Phi}Q_R$ and of the flippers $P_L$, $P_R$. The antibaryons $\epsilon_LQ_L^3$ and $\epsilon_RQ_R^3$ give the $\mathbf{70}$, which completes the $\mathbf{133}$ of $\mathfrak e_7$, and the Coulomb branch generator is $\epsilon_L\epsilon_RC_LC_R\Phi^2$, with $\Delta=4$. The index agrees with the $E_7$ index of Ref.~\cite{oldE7}, obtained from a different Lagrangian, to the order we computed (Appendix~\ref{app:full}), and the Coulomb limit is exactly $(1-\eta^4)^{-1}$ \cite{companion}. In this Lagrangian both mass deformations of the figure can be followed explicitly: one gives a Lagrangian for $E_6$ and the other $\mathcal N=2$ $\SU(2)$ with six flavors (Appendix~\ref{app:charges}).

\begin{figure*}[t]
\figCthree
\end{figure*}
\begin{figure*}[t]
\figSixB
\end{figure*}
\lettersection{The twisted series}
Figures~\ref{fig:c5}, \ref{fig:c3} and~\ref{fig:e6b} have a single gauge group $\SU(K)$, with $K=6$, $4$ and $5$, an antisymmetric tensor $A$, a symmetric tensor $S$ and $2K-2$ antifundamentals $Q$, which carry the symplectic flavor symmetry $\mathfrak{usp}(2K-2)$, with invariant tensor $J$. The GHLS quiver for the Argyres--Wittig theory (Fig.~\ref{fig:c2} in Appendix~\ref{app:ghls}) has the same structure with $K=3$. In Figs.~\ref{fig:c5} and~\ref{fig:c3} the whole flavor symmetry is manifest. The moment maps of the symplectic factor are the mesons $Q^{\tens}SQ$. In Fig.~\ref{fig:c3} the instanton symmetry $\SO(3)_I$ rotates the triplet $Q_\star^u$, and its moment map is the triplet of flippers $P_{\star u}$. In Figs.~\ref{fig:c5} and~\ref{fig:c3} the Higgs branch generators of dimension three are baryons, and the Coulomb branch generator is built with two epsilon tensors of $\SU(K)$, as listed in the figures. The magnetic quivers follow Refs.~\cite{MQ,Zafrir}. The Schur indices of Figs.~\ref{fig:c5} and~\ref{fig:c3} agree with those of class-S realizations of the same SCFTs (Appendix~\ref{sec:schur}), and the Coulomb limits of the two integrals are $1+\eta^6$ and $1+\eta^4$, through $\Delta=6$ and $5$ respectively \cite{companion}. With all the $\mathfrak{usp}(10)$ fugacities kept, the Schur index of Fig.~\ref{fig:c5} also shows the quadratic null relation of the chiral algebra of the $C_5$ theory \cite{BDMMR}, the analog of the Joseph relations of $E_8$, and a stress tensor that is independent of the Sugawara tensor (Appendix~\ref{sec:schur}).

\topic{A new Lagrangian for $E_6$} Figure~\ref{fig:e6b} has the matter content and the superpotential of Fig.~\ref{fig:c5}, with $K=5$. Only $\mathfrak{usp}(8)\subset\mathfrak e_6$ is manifest: the $\mathbf{36}$ mesons $Q^{\tens}SQ$ and the $\mathbf{42}$ baryons $\epsilon_cQ^4Q_{\star+}$ fill the adjoint $\mathbf{78}$ of $\mathfrak e_6$, and the Coulomb branch generator is $\epsilon_cA^2(SQ_{\star+})$, with $\Delta=3$. The full index agrees with that of the GHLS quiver for $E_6$, and the Schur limit with the Schur index of $E_6$, to the orders we computed (Appendices~\ref{sec:schur} and~\ref{app:full}). The Coulomb limit is $1+\eta^3+\eta^6$ through degree six.

\lettersection{Tests common to the six Lagrangians}
Table~\ref{tab:data} collects the six Lagrangians. In each of them the 't~Hooft anomalies of the elementary fields reproduce the central charges and the flavor levels of the SCFT (Appendix~\ref{app:anomalies}). The Schur limit of the index gives a second common test, which we also apply to the two GHLS quivers. In an $\mathcal N=2$ SCFT this limit depends on a single variable $q$, while the index of the $\mathcal N=1$ Lagrangian keeps one more. In all eight quivers the extra variable drops out through $q^8$ and the result agrees with the Schur index of the SCFT \cite{GRRY,LPR,BeemPeelaers,MLDE,companion} (Table~\ref{tab:schur6}). The full index keeps information that the Schur limit loses. In all eight quivers it contains the contribution of the multiplet of the second supercurrent, with coefficient one and neutral under the flavor symmetry (Appendix~\ref{sec:supercurrent}). 
\topic{A three-dimensional test} All eight circle reductions pass $F$-maximization. For each of $E_7$ and $E_6$, two distinct Lagrangians reproduce the same $S^3$ free energy as the three-dimensional mirror. For $E_8$ the partition function agrees with the mirror value $1/(4658179125600\,\pi)$ to a relative precision of $2\times10^{-10}$ (Appendix~\ref{app:F}).

\begin{table}[h]
\tcap{tab:data}{The six $\mathcal N=1$ Lagrangians, in the order of Figs.~\ref{fig:e8}--\ref{fig:e6b}, and their rank-one $\mathcal N=2$ SCFTs. The third column gives the part of the flavor algebra of the SCFT that is manifest in the Lagrangian. $\Delta$ is the dimension of the Coulomb branch generator, and $a$, $c$ are the central charges \cite{ALLM}, reproduced by the 't~Hooft anomalies of the elementary fields.}
\centering\setlength{\tabcolsep}{2.6pt}\footnotesize
\begin{tabular}{@{}lllrrr@{}}\toprule
SCFT & Gauge group & Manifest & $\Delta$ & $24a$ & $12c$\\\midrule
$E_8$ & $\SU(7)\times\Sp(4)\times\SU(2)$ & $\mathfrak{su}(8)\oplus\mathfrak u(1)$ & 6 & 95 & 62\\
$E_7$ & $\SU(5)\times\Sp(2)\times\SU(2)$ & $\mathfrak{su}(6)\oplus\mathfrak u(1)^2$ & 4 & 59 & 38\\
$E_7$ & $\SU(3)\times\SU(3)$ & $\mathfrak{su}(7)\oplus\mathfrak u(1)$ & 4 & 59 & 38\\
$C_5$ & $\SU(6)$ & $\mathfrak{usp}(10)$ & 6 & 82 & 49\\
$C_3\times A_1$ & $\SU(4)$ & $\mathfrak{usp}(6)\oplus\mathfrak{so}(3)$ & 4 & 50 & 29\\
$E_6$ & $\SU(5)$ & $\mathfrak{usp}(8)$ & 3 & 41 & 26\\\bottomrule
\end{tabular}
\end{table}

\lettersection{Open questions}
Three points deserve further work. First, the vanishing flavor central charge of $\SU(2)_{\rm fake}$ forces it to act trivially in the infrared, and the index shows the expected cancellations, but how the charged operators leave the chiral ring remains to be understood. Second, in Fig.~\ref{fig:c3} the gauge invariant $\Pf A$ cancels in the index, and its fate in the quantum chiral ring is open. Third, most of the other mass deformations listed in the figures remain to be derived in the $\mathcal N=1$ Lagrangians. Along $E_8\to E_7\to E_6$ and $C_5\to C_3\times A_1$ the ranks of the gauge groups decrease, so these flows must involve a change of description, presumably through the deconfinement of the two-index tensors \cite{Berkooz,BBS}. The flow $C_3\times A_1\to C_2\times\U(1)$ is instead classical: the deformation of Fig.~\ref{fig:c3} Higgses $\SU(4)$ to $\SU(3)$ and leaves the GHLS quiver for the Argyres--Wittig theory \cite{companion}. The deformations to $\mathcal N=2$ gauge theories are visible classically in the two GHLS quivers \cite{GHLS} and in Fig.~\ref{fig:e7b}, and can be followed through dualities in Fig.~\ref{fig:e7}, while in Figs.~\ref{fig:e8}, \ref{fig:c5}, \ref{fig:c3} and~\ref{fig:e6b} they require a quantum analysis.
\begin{acknowledgments}
I am grateful to Sara Pasquetti for comments on the draft. I used Astra 6.2 (OpenAI) and Claude Opus 5.5 and Claude Fable 5.2 (Anthropic) in the preparation of this work, and I take responsibility for its content. I thank Anthropic for access to Claude through the Claude Team plan for scientists.
\end{acknowledgments}

\clearpage
\onecolumngrid
\raggedbottom
\appendix
\setcounter{secnumdepth}{1}
\section{Charges of the elementary fields}\label{app:charges}
Tables~\ref{tab:chE8}--\ref{tab:chC2} give all abelian charges of the elementary chiral scalars in the six Lagrangians and the two GHLS quivers. Under the Cartans $r$ and $j=2I_3$ of the infrared $\mathcal N=2$ R-symmetry, every superpotential term has $(r,j)=(2,2)$. In each pair of bifundamentals we use $r(\Phi)=2$ and $r(\widehat{\Phi})=0$. The figures give the superconformal R-charge $\rsc=(r+2j)/3$. The generator of $\U(1)_t$ is $F_t=(j-r)/2$. The other abelian flavor charges are $q_O$, normalized so that $Q\widehat{\Phi}$ has $q_O=1$, the instanton charges $q_I$ of $E_7$ and $C_2\times\U(1)$, $G$ of Fig.~\ref{fig:e7b} and $q_z$ of $E_6$. Every superpotential term is neutral under these charges, which are free of gauge anomalies (Appendix~\ref{app:anomalies}). In each Lagrangian, the listed generators span the abelian flavor symmetries with these two properties that commute with the manifest nonabelian flavor group. A Coulomb primary has $(r,j)=(2\Delta,0)$ and a Higgs primary has $(r,j)=(0,\Delta)$. On a chiral fermion the R-charges are $(r-1,j-1)$; on a gaugino they are $(1,1)$. The multiplicities $d$ include gauge and flavor dimensions. All traces in what follows are over Weyl fermions. In the superpotentials of the figures the indices of symplectic groups, including $\SU(2)$, are contracted with their invariant antisymmetric form $J$, which we do not write, except for the symplectic flavor symmetry of the single-node quivers; $\epsilon_c$ is the epsilon tensor of the color group. In the appendices we write explicitly the invariant tensor $J$ of the symplectic gauge node, which is left implicit in Figs.~\ref{fig:e8}, \ref{fig:e7} and~\ref{fig:e6}. In Figs.~\ref{fig:c5}, \ref{fig:c3} and~\ref{fig:c2} the Coulomb branch generator is built with two epsilon tensors of the color group: in $\epsilon_c\epsilon_c$ each two-index tensor has one index on each epsilon, the two fundamentals in $C^2$ or $(SQ_{\star+})^2$ sit one on each epsilon, and the exponents count the factors. In Fig.~\ref{fig:e6b} there is a single epsilon, which contracts the four indices of $A^2$ and the index of $SQ_{\star+}$.

\par\noindent\begin{minipage}{\linewidth}
\begin{center}\small
\tcap{tab:chE8}{Chiral fields of the $E_8$ Lagrangian of Fig.~\ref{fig:e8}. Here $c,h,u,f,\ell$ are the defining representations of $\SU(7)$, $\Sp(4)$, $\SU(2)$, $\SU(8)$ and $\SU(2)_{\rm fake}$.}
{\renewcommand{\arraystretch}{1.32}\setlength{\tabcolsep}{5pt}
\begin{tabular}{@{}llcccccc@{}}\toprule
Field & Representation & $d$ & $r$ & $j$ & $\rsc$ & $F_t$ & $q_O$\\\midrule
$A$ & $\wedge^2\bar c$ & $21$ & $0$ & $\tfrac{4}{7}$ & $\tfrac{8}{21}$ & $\tfrac{2}{7}$ & $-\tfrac{8}{7}$\\
$\Phi$ & $c\,h$ & $28$ & $2$ & $\tfrac{5}{7}$ & $\tfrac{8}{7}$ & $-\tfrac{9}{14}$ & $\tfrac{4}{7}$\\
$\widehat{\Phi}$ & $c\,h$ & $28$ & $0$ & $\tfrac{5}{7}$ & $\tfrac{10}{21}$ & $\tfrac{5}{14}$ & $\tfrac{4}{7}$\\
$C$ & $c\,\ell$ & $14$ & $1$ & $-\tfrac{2}{7}$ & $\tfrac{1}{7}$ & $-\tfrac{9}{14}$ & $\tfrac{4}{7}$\\
$C_d$ & $c\,\ell$ & $14$ & $1$ & $\tfrac{12}{7}$ & $\tfrac{31}{21}$ & $\tfrac{5}{14}$ & $\tfrac{4}{7}$\\
$Q$ & $\bar c\,f$ & $56$ & $0$ & $\tfrac{2}{7}$ & $\tfrac{4}{21}$ & $\tfrac{1}{7}$ & $\tfrac{3}{7}$\\
$Q_d$ & $\bar c\,u$ & $14$ & $0$ & $\tfrac{9}{7}$ & $\tfrac{6}{7}$ & $\tfrac{9}{14}$ & $-\tfrac{4}{7}$\\
$D$ & $c$ & $7$ & $2$ & $-\tfrac{16}{7}$ & $-\tfrac{6}{7}$ & $-\tfrac{15}{7}$ & $-\tfrac{24}{7}$\\
$S$ & $h\,\bar f$ & $32$ & $0$ & $1$ & $\tfrac{2}{3}$ & $\tfrac{1}{2}$ & $-1$\\
$R$ & $\bar f\,\ell$ & $16$ & $1$ & $2$ & $\tfrac{5}{3}$ & $\tfrac{1}{2}$ & $-1$\\
$S_d$ & $h\,u$ & $8$ & $2$ & $0$ & $\tfrac{2}{3}$ & $-1$ & $0$\\
$R_d$ & $u\,\ell$ & $4$ & $1$ & $-1$ & $-\tfrac{1}{3}$ & $-1$ & $0$\\
$P$ & $\bar f$ & $8$ & $0$ & $4$ & $\tfrac{8}{3}$ & $2$ & $3$\\
$P_d$ & $u$ & $2$ & $0$ & $3$ & $2$ & $\tfrac{3}{2}$ & $4$\\
$M$ & $\mathbf 1$ & $1$ & $0$ & $4$ & $\tfrac{8}{3}$ & $2$ & $0$\\
\bottomrule\end{tabular}}
\end{center}
\end{minipage}\par\medskip
For example, in Table~\ref{tab:chE8} the composite $Q_dC$ has $r=j=1$, so its square has the R-charges of a superpotential term. $R_d$ has $j=-1$, and the coupling to $M$ restores $j=2$. Negative charges of gauge-variant elementary fields are allowed.

\paragraph{Nilpotent vevs and the frame of Fig.~\ref{fig:e8}.} Figure~\ref{fig:e8} follows from the rank-two member of the $E_7$ family, $\mathcal T_2[D_8A_1]$ in the notation of Ref.~\cite{companion}. This theory has the quiver of Fig.~\ref{fig:e7} with gauge group $\SU(7)\times\Sp(4)\times\SU(2)$ and flavor group $\SU(8)$, and a nilpotent vev for the moment map of $\SU(2)_I$ lowers its Coulomb rank by one. A vev for the lowest-weight component $M_-$ turns $M_-(Q_dC)^2$ into the quartic $(Q_dC)^2$ and leaves $R_d$ massless, which gives Fig.~\ref{fig:e8} with $M=M_+$. We use this frame because $W$ is at most quartic, the entire $\mathbf{128}$ consists of baryons and every field with $r=0$ has $2I_3>0$.

A vev for $M_+$ gives $R_d$ a mass and leaves $(Q_dC_d)^2+M_-(Q_dC)^2$ in $W$. The baryons $\epsilon_cA^2QQ_d^2$, $\epsilon_cAQ^3Q_d^2$, $\epsilon_cQ^5Q_d^2$ and the flipper $P$ now give the $\mathbf{128}$. The field $Q_d$ has $(r,2I_3)=(0,-3/7)$ and contributes $q^{-3/14}$ in the Schur grading, obstructing a direct expansion. In this frame a holomorphic field redefinition decouples $M_0$ \cite{companion}. The Weyl reflection of the emergent $\SU(2)_I$ exchanges the two vevs in the IR. This motivates omitting $M_0$ in Fig.~\ref{fig:e8}, where its coupling to $\mathcal O=R_d\cdot(Q_dC)$ survives classically. In that quiver $\mathcal O$ is nonzero but $\mathcal O^2=0$ in the classical chiral ring \cite[Appendix~C]{companion}. The vanishing net contribution at $\Delta=1$ in the Coulomb index (Appendix~\ref{app:full}) leaves the quantum fate of $\mathcal O$ open.

In the same way Fig.~\ref{fig:c5} follows from the rank-two member of the family of Fig.~\ref{fig:c3}, $\mathcal T_2[C_5A_1]$, which has gauge group $\SU(6)$ and flavor group $\Sp(10)\times\SO(3)_I$. A vev for the highest-weight component of the triplet $P_\star$ gives a mass to $C$ and to one component of $Q_\star$, and leaves $Q_{\star0}$, $Q_{\star+}$ and the singlet $\sigma=P_{\star-}$. Here $\SO(3)_I$ is manifest, so there is a single frame.

\paragraph{Mass deformations of the two-node quiver.} In Fig.~\ref{fig:e7b} both mass deformations of the figure can be followed explicitly \cite{companion}. After $\delta W=Q_L^7\widehat{\Phi}Q_{R,7}$, the redefinition $\widehat{\Phi}_{\rm new}=\Phi+\widehat{\Phi}_{\rm old}$ gives the infrared superpotential $\Phi\sum_{a\le6}Q_L^aQ_{R,a}+\widehat{\Phi}Q_L^7Q_{R,7}+\epsilon_L\epsilon_R\,\Phi\widehat{\Phi}^2$ plus the flips, whose Schur limit is that of $E_6$. After $\delta W=P_{L,7}+P_R^7$ the F-terms Higgs the two nodes to their diagonal $\SU(2)$ and leave $\mathcal N=2$ $\SU(2)$ with six flavors. In the mesons $Q_L\widehat{\Phi}Q_R$ of Fig.~\ref{fig:e7b} the trace equals $\epsilon_L\epsilon_R\widehat{\Phi}^3$ up to normalization, by the F-term of $\Phi$.

\par\noindent\begin{minipage}{\linewidth}
\begin{center}\small
\tcap{tab:chE7}{Chiral fields of the $E_7$ Lagrangian of Fig.~\ref{fig:e7}, with $c,h,u,f,\ell$ the defining representations of $\SU(5)$, $\Sp(2)$, $\SU(2)$, $\SU(6)$ and $\SU(2)_{\rm fake}$. The instanton charge is $q_I=2t^I_3$, equal to $\pm1$ on a doublet of $\SU(2)_I$.}
{\renewcommand{\arraystretch}{1.32}\setlength{\tabcolsep}{5pt}
\begin{tabular}{@{}llccccccc@{}}\toprule
Field & Representation & $d$ & $r$ & $j$ & $\rsc$ & $F_t$ & $q_O$ & $q_I$\\\midrule
$A$ & $\wedge^2\bar c$ & $10$ & $0$ & $\tfrac{4}{5}$ & $\tfrac{8}{15}$ & $\tfrac{2}{5}$ & $-\tfrac{6}{5}$ & $-\tfrac{2}{5}$\\
$\Phi$ & $c\,h$ & $10$ & $2$ & $\tfrac{3}{5}$ & $\tfrac{16}{15}$ & $-\tfrac{7}{10}$ & $\tfrac{3}{5}$ & $\tfrac{1}{5}$\\
$\widehat{\Phi}$ & $c\,h$ & $10$ & $0$ & $\tfrac{3}{5}$ & $\tfrac{2}{5}$ & $\tfrac{3}{10}$ & $\tfrac{3}{5}$ & $\tfrac{1}{5}$\\
$C$ & $c\,\ell$ & $10$ & $1$ & $-\tfrac{2}{5}$ & $\tfrac{1}{15}$ & $-\tfrac{7}{10}$ & $\tfrac{3}{5}$ & $\tfrac{1}{5}$\\
$C_d$ & $c\,\ell$ & $10$ & $1$ & $\tfrac{8}{5}$ & $\tfrac{7}{5}$ & $\tfrac{3}{10}$ & $\tfrac{3}{5}$ & $\tfrac{1}{5}$\\
$Q$ & $\bar c\,f$ & $30$ & $0$ & $\tfrac{2}{5}$ & $\tfrac{4}{15}$ & $\tfrac{1}{5}$ & $\tfrac{2}{5}$ & $-\tfrac{1}{5}$\\
$Q_d$ & $\bar c\,u$ & $10$ & $0$ & $\tfrac{2}{5}$ & $\tfrac{4}{15}$ & $\tfrac{1}{5}$ & $-\tfrac{3}{5}$ & $\tfrac{4}{5}$\\
$D$ & $c$ & $5$ & $2$ & $-\tfrac{2}{5}$ & $\tfrac{2}{5}$ & $-\tfrac{6}{5}$ & $-\tfrac{12}{5}$ & $-\tfrac{4}{5}$\\
$S$ & $h\,\bar f$ & $12$ & $0$ & $1$ & $\tfrac{2}{3}$ & $\tfrac{1}{2}$ & $-1$ & $0$\\
$R$ & $\bar f\,\ell$ & $12$ & $1$ & $2$ & $\tfrac{5}{3}$ & $\tfrac{1}{2}$ & $-1$ & $0$\\
$S_d$ & $h\,u$ & $4$ & $2$ & $1$ & $\tfrac{4}{3}$ & $-\tfrac{1}{2}$ & $0$ & $-1$\\
$R_d$ & $u\,\ell$ & $4$ & $1$ & $0$ & $\tfrac{1}{3}$ & $-\tfrac{1}{2}$ & $0$ & $-1$\\
$P$ & $\bar f$ & $6$ & $0$ & $2$ & $\tfrac{4}{3}$ & $1$ & $2$ & $1$\\
$P_d$ & $u$ & $2$ & $0$ & $2$ & $\tfrac{4}{3}$ & $1$ & $3$ & $0$\\
$M_+$ & $\mathbf 1$ & $1$ & $0$ & $2$ & $\tfrac{4}{3}$ & $1$ & $0$ & $2$\\
$M_0$ & $\mathbf 1$ & $1$ & $0$ & $2$ & $\tfrac{4}{3}$ & $1$ & $0$ & $0$\\
$M_-$ & $\mathbf 1$ & $1$ & $0$ & $2$ & $\tfrac{4}{3}$ & $1$ & $0$ & $-2$\\
\bottomrule\end{tabular}}
\end{center}
\end{minipage}\par\medskip

\par\noindent\begin{minipage}[t]{.485\linewidth}
\begin{center}\small
\tcap{tab:chC5}{Chiral fields of the $C_5$ Lagrangian of Fig.~\ref{fig:c5}, with $c$ and $f$ the defining representations of $\SU(6)$ and $\Sp(10)$. The only abelian flavor symmetry is $\U(1)_t$.}
{\renewcommand{\arraystretch}{1.32}\setlength{\tabcolsep}{5pt}
\begin{tabular}{@{}llccccc@{}}\toprule
Field & Representation & $d$ & $r$ & $j$ & $\rsc$ & $F_t$\\\midrule
$A$ & $\wedge^2c$ & $15$ & $\tfrac{7}{3}$ & $\tfrac{1}{3}$ & $1$ & $-1$\\
$S$ & $\mathrm{Sym}^2c$ & $21$ & $\tfrac{1}{3}$ & $\tfrac{1}{3}$ & $\tfrac{1}{3}$ & $0$\\
$Q$ & $\bar c\,f$ & $60$ & $-\tfrac{1}{6}$ & $\tfrac{5}{6}$ & $\tfrac{1}{2}$ & $\tfrac{1}{2}$\\
$Q_{\star0}$ & $\bar c$ & $6$ & $\tfrac{5}{6}$ & $\tfrac{5}{6}$ & $\tfrac{5}{6}$ & $0$\\
$Q_{\star+}$ & $\bar c$ & $6$ & $\tfrac{5}{6}$ & $-\tfrac{7}{6}$ & $-\tfrac{1}{2}$ & $-1$\\
$P$ & $f$ & $10$ & $1$ & $2$ & $\tfrac{5}{3}$ & $\tfrac{1}{2}$\\
$\sigma$ & $\mathbf 1$ & $1$ & $0$ & $4$ & $\tfrac{8}{3}$ & $2$\\
\bottomrule\end{tabular}}
\end{center}
\end{minipage}\hfill\begin{minipage}[t]{.485\linewidth}
\begin{center}\small
\tcap{tab:chC3}{Chiral fields of the $C_3\times A_1$ Lagrangian of Fig.~\ref{fig:c3}, with $c$ and $f$ the defining representations of $\SU(4)$ and $\Sp(6)$, and $\mathbf 3_I$ the vector of $\SO(3)_I$. The only abelian flavor symmetry is $\U(1)_t$.}
{\renewcommand{\arraystretch}{1.32}\setlength{\tabcolsep}{5pt}
\begin{tabular}{@{}llccccc@{}}\toprule
Field & Representation & $d$ & $r$ & $j$ & $\rsc$ & $F_t$\\\midrule
$A$ & $\wedge^2c$ & $6$ & $\tfrac{5}{2}$ & $\tfrac{1}{2}$ & $\tfrac{7}{6}$ & $-1$\\
$S$ & $\mathrm{Sym}^2c$ & $10$ & $\tfrac{1}{2}$ & $\tfrac{1}{2}$ & $\tfrac{1}{2}$ & $0$\\
$Q$ & $\bar c\,f$ & $24$ & $-\tfrac{1}{4}$ & $\tfrac{3}{4}$ & $\tfrac{5}{12}$ & $\tfrac{1}{2}$\\
$Q_\star$ & $\bar c\,\mathbf 3_I$ & $12$ & $\tfrac{3}{4}$ & $\tfrac{3}{4}$ & $\tfrac{3}{4}$ & $0$\\
$C$ & $c$ & $4$ & $\tfrac{5}{4}$ & $-\tfrac{3}{4}$ & $-\tfrac{1}{12}$ & $-1$\\
$P$ & $f$ & $6$ & $1$ & $2$ & $\tfrac{5}{3}$ & $\tfrac{1}{2}$\\
$P_\star$ & $\mathbf 3_I$ & $3$ & $0$ & $2$ & $\tfrac{4}{3}$ & $1$\\
\bottomrule\end{tabular}}
\end{center}
\end{minipage}\par\medskip

\par\noindent\begin{minipage}[t]{.485\linewidth}
\begin{center}\small
\tcap{tab:chE7b}{Chiral fields of the two-node $E_7$ Lagrangian of Fig.~\ref{fig:e7b}, with $c_1$, $c_2$ and $f$ the defining representations of the two $\SU(3)$ factors and of $\SU(7)$. The two bifundamentals are fundamentals of both nodes.}
{\renewcommand{\arraystretch}{1.32}\setlength{\tabcolsep}{5pt}
\begin{tabular}{@{}llcccccc@{}}\toprule
Field & Representation & $d$ & $r$ & $j$ & $\rsc$ & $F_t$ & $G$\\\midrule
$\widehat{\Phi}$ & $c_1\,c_2$ & $9$ & $0$ & $\tfrac{2}{3}$ & $\tfrac{4}{9}$ & $\tfrac{1}{3}$ & $0$\\
$\Phi$ & $c_1\,c_2$ & $9$ & $2$ & $\tfrac{2}{3}$ & $\tfrac{10}{9}$ & $-\tfrac{2}{3}$ & $0$\\
$C_L$ & $c_1$ & $3$ & $2$ & $-\tfrac{2}{3}$ & $\tfrac{2}{9}$ & $-\tfrac{4}{3}$ & $7$\\
$C_R$ & $c_2$ & $3$ & $2$ & $-\tfrac{2}{3}$ & $\tfrac{2}{9}$ & $-\tfrac{4}{3}$ & $-7$\\
$Q_L$ & $\bar c_1\,f$ & $21$ & $0$ & $\tfrac{2}{3}$ & $\tfrac{4}{9}$ & $\tfrac{1}{3}$ & $-1$\\
$Q_R$ & $\bar c_2\,\bar f$ & $21$ & $0$ & $\tfrac{2}{3}$ & $\tfrac{4}{9}$ & $\tfrac{1}{3}$ & $1$\\
$P_L$ & $\bar f$ & $7$ & $0$ & $2$ & $\tfrac{4}{3}$ & $1$ & $-6$\\
$P_R$ & $f$ & $7$ & $0$ & $2$ & $\tfrac{4}{3}$ & $1$ & $6$\\
\bottomrule\end{tabular}}
\end{center}
\end{minipage}\hfill\begin{minipage}[t]{.485\linewidth}
\begin{center}\small
\tcap{tab:chE6b}{Chiral fields of the $\SU(5)$ Lagrangian for $E_6$ of Fig.~\ref{fig:e6b}, with $c$ and $f$ the defining representations of $\SU(5)$ and $\Sp(8)$. The only abelian flavor symmetry is $\U(1)_t$.}
{\renewcommand{\arraystretch}{1.32}\setlength{\tabcolsep}{5pt}
\begin{tabular}{@{}llccccc@{}}\toprule
Field & Representation & $d$ & $r$ & $j$ & $\rsc$ & $F_t$\\\midrule
$A$ & $\wedge^2c$ & $10$ & $\tfrac{12}{5}$ & $\tfrac{2}{5}$ & $\tfrac{16}{15}$ & $-1$\\
$S$ & $\mathrm{Sym}^2c$ & $15$ & $\tfrac{2}{5}$ & $\tfrac{2}{5}$ & $\tfrac{2}{5}$ & $0$\\
$Q$ & $\bar c\,f$ & $40$ & $-\tfrac{1}{5}$ & $\tfrac{4}{5}$ & $\tfrac{7}{15}$ & $\tfrac{1}{2}$\\
$Q_{\star0}$ & $\bar c$ & $5$ & $\tfrac{4}{5}$ & $\tfrac{4}{5}$ & $\tfrac{4}{5}$ & $0$\\
$Q_{\star+}$ & $\bar c$ & $5$ & $\tfrac{4}{5}$ & $-\tfrac{6}{5}$ & $-\tfrac{8}{15}$ & $-1$\\
$P$ & $f$ & $8$ & $1$ & $2$ & $\tfrac{5}{3}$ & $\tfrac{1}{2}$\\
$\sigma$ & $\mathbf 1$ & $1$ & $0$ & $4$ & $\tfrac{8}{3}$ & $2$\\
\bottomrule\end{tabular}}
\end{center}
\end{minipage}\par\medskip
\begingroup\interlinepenalty=10000
Figures~\ref{fig:e6} and~\ref{fig:c2} specialize Eqs.~(3.22) and~(3.11) of GHLS~\cite{GHLS} to rank one. In Fig.~\ref{fig:e6} and Table~\ref{tab:chE6} we use the charge $q_O=-q_y$ in place of the GHLS charge $q_y$, so that the three quivers with a symplectic gauge node share the same normalization. In Fig.~\ref{fig:c2} and Table~\ref{tab:chC2} the GHLS $\U(1)_z$ is $\SO(2)_I$. Both superpotentials have $(r,j)=(2,2)$ term by term.\par\endgroup

\par\noindent\begin{minipage}[t]{.485\linewidth}
\begin{center}\small
\tcap{tab:chE6}{Chiral fields of the GHLS quiver for $E_6$ of Fig.~\ref{fig:e6}, with $c,h,f$ the defining representations of $\SU(3)$, $\Sp(2)$ and $\SU(5)$. The two spinors of $\mathfrak{so}(10)$ have $q_z=\pm1$.}
{\renewcommand{\arraystretch}{1.32}\setlength{\tabcolsep}{5pt}
\begin{tabular}{@{}llccccccc@{}}\toprule
Field & Representation & $d$ & $r$ & $j$ & $\rsc$ & $F_t$ & $q_O$ & $q_z$\\\midrule
$A$ & $\wedge^2\bar c$ & $3$ & $0$ & $\tfrac{4}{3}$ & $\tfrac{8}{9}$ & $\tfrac{2}{3}$ & $-\tfrac{5}{3}$ & $\tfrac{2}{3}$\\
$\Phi$ & $c\,h$ & $6$ & $2$ & $\tfrac{1}{3}$ & $\tfrac{8}{9}$ & $-\tfrac{5}{6}$ & $\tfrac{5}{6}$ & $-\tfrac{1}{3}$\\
$\widehat{\Phi}$ & $c\,h$ & $6$ & $0$ & $\tfrac{1}{3}$ & $\tfrac{2}{9}$ & $\tfrac{1}{6}$ & $\tfrac{5}{6}$ & $-\tfrac{1}{3}$\\
$Q$ & $\bar c\,f$ & $15$ & $0$ & $\tfrac{2}{3}$ & $\tfrac{4}{9}$ & $\tfrac{1}{3}$ & $\tfrac{1}{6}$ & $\tfrac{1}{3}$\\
$Q_d$ & $\bar c$ & $3$ & $0$ & $\tfrac{2}{3}$ & $\tfrac{4}{9}$ & $\tfrac{1}{3}$ & $-\tfrac{5}{6}$ & $-\tfrac{5}{3}$\\
$D$ & $c$ & $3$ & $2$ & $-\tfrac{2}{3}$ & $\tfrac{2}{9}$ & $-\tfrac{4}{3}$ & $-\tfrac{5}{3}$ & $\tfrac{2}{3}$\\
$S$ & $h\,\bar f$ & $10$ & $0$ & $1$ & $\tfrac{2}{3}$ & $\tfrac{1}{2}$ & $-1$ & $0$\\
$S_d$ & $h$ & $2$ & $2$ & $1$ & $\tfrac{4}{3}$ & $-\tfrac{1}{2}$ & $0$ & $2$\\
$P$ & $\bar f$ & $5$ & $0$ & $2$ & $\tfrac{4}{3}$ & $1$ & $\tfrac{3}{2}$ & $-1$\\
$P_d$ & $\mathbf 1$ & $1$ & $0$ & $2$ & $\tfrac{4}{3}$ & $1$ & $\tfrac{5}{2}$ & $1$\\
$m$ & $\mathbf 1$ & $1$ & $0$ & $2$ & $\tfrac{4}{3}$ & $1$ & $0$ & $0$\\
\bottomrule\end{tabular}}
\end{center}
\end{minipage}\hfill\begin{minipage}[t]{.485\linewidth}
\begin{center}\small
\tcap{tab:chC2}{Chiral fields of the GHLS quiver for $C_2\times\U(1)$ of Fig.~\ref{fig:c2}, with $c$ and $f$ the defining representations of $\SU(3)$ and $\Sp(4)$. The components $Q_{\star\pm}$ of the $\SO(2)_I$ vector have $q_I=\pm1$.}
{\renewcommand{\arraystretch}{1.32}\setlength{\tabcolsep}{5pt}
\begin{tabular}{@{}llcccccc@{}}\toprule
Field & Representation & $d$ & $r$ & $j$ & $\rsc$ & $F_t$ & $q_I$\\\midrule
$A$ & $\wedge^2c$ & $3$ & $\tfrac{8}{3}$ & $0$ & $\tfrac{8}{9}$ & $-\tfrac{4}{3}$ & $0$\\
$S$ & $\mathrm{Sym}^2c$ & $6$ & $\tfrac{2}{3}$ & $0$ & $\tfrac{2}{9}$ & $-\tfrac{1}{3}$ & $0$\\
$Q$ & $\bar c\,f$ & $12$ & $-\tfrac{1}{3}$ & $1$ & $\tfrac{5}{9}$ & $\tfrac{2}{3}$ & $0$\\
$Q_{\star+}$ & $\bar c$ & $3$ & $\tfrac{2}{3}$ & $1$ & $\tfrac{8}{9}$ & $\tfrac{1}{6}$ & $1$\\
$Q_{\star-}$ & $\bar c$ & $3$ & $\tfrac{2}{3}$ & $1$ & $\tfrac{8}{9}$ & $\tfrac{1}{6}$ & $-1$\\
$\phi$ & $\mathbf 1$ & $1$ & $0$ & $2$ & $\tfrac{4}{3}$ & $1$ & $0$\\
\bottomrule\end{tabular}}
\end{center}
\end{minipage}\par\medskip
The tables specify the elliptic-gamma arguments of every field, including the flippers, and allow independent anomaly checks (Appendix~\ref{app:anomalies}).

\section{Gauge, flavor and Weyl anomalies}\label{app:anomalies}
The cubic $\SU(K)$ anomaly coefficients of the two-index antisymmetric and symmetric are $K-4$ and $K+4$, in fundamental units. Complex conjugation reverses the sign. In the $E_8$ quiver the fundamentals give $4+4+2+2+1=13$. The antifundamentals contribute $-(8+2)$ and $\wedge^2\overline{\mathbf7}$ contributes $-3$. In the $E_7$ frame the corresponding sum is $9-8-1=0$. The symplectic factors see 24 and 18 fundamentals, and the bottom $\SU(2)$ factors see 14 and 10 doublets, respectively. Their mod-two gauge anomalies vanish. In the single-node quivers, the tensors contribute $2K$. For $C_5$ there are $2K-2$ top antifundamentals and two more antifundamentals $Q_{\star0}$, $Q_{\star+}$. For $C_3\times A_1$ there are six $Q$'s, three $Q_\star$'s and one fundamental $C$.

A nonanomalous trial $R$ must obey $T(\mathrm{adj})+\sum_iT(\mathcal R_i)(R_i-1)=0$ for every gauge factor. For instance, for $\SU(6)$ and the $C_5$ charge $r$, the symplectic top gives ten copies of the color antifundamental. The sum reads
\[
 6+2(7/3-1)+4(1/3-1)+5(-1/6-1)+(5/6-1)=0.
\]
Using $j$ in place of $r$ gives $6+2(-2/3)+4(-2/3)+5(-1/6)+\tfrac12(-1/6-13/6)=0$. Both checks are linear and hence hold for $\rsc$ as well.

Let $d_G$ denote the total dimension of the gauge group. All six abelian traces follow from one sum,
\begin{equation}
 {\cal A}_{ab}= \Tr r^a I_3^{\,b}
 =2^{-b}d_G+\sum_i d_i(r_i-1)^a\big[(j_i-1)/2\big]^b,\qquad a+b=1,3 .
 \label{eq:ledger}
\end{equation}
As an example, in $E_8$ the $r=2$ matter has $28+7+8=43$ components. The $r=0$ matter has $21+28+56+14+32+8+2+1=162$. The rest has $r=1$. Thus $\Tr r=\Tr r^3=61+43-162=-58$. Keeping the fractions in Table~\ref{tab:chE8} gives $\Tr r I_3^2=11/2$. For the single-node theories the individual fermion $r$ charges are fractional, so equality of the linear and cubic traces is a separate check.

\par\noindent\begin{minipage}{\linewidth}\begin{center}\small
\tcap{tab:sums}{Direct UV traces and effective counts. $\Tr I_3$, $\Tr I_3^3$ and $\Tr r^2I_3$ vanish separately in each row. $d_{\rm ch}$ is the total number of elementary chiral components.}
\begin{tabular}{@{}lrrrrrrr@{}}\toprule
$\mathcal N=2$ SCFT&$d_G$&$d_{\rm ch}$&$\Tr r$&$\Tr r^3$&$\Tr rI_3^2$&$n_v$&$n_h$\\\midrule
$E_8$ &61&253&$-58$&$-58$&$11/2$&11&40\\
$E_7$, Fig.~\ref{fig:e7} &30&138&$-34$&$-34$&$7/2$&7&24\\
$C_5$ &35&119&$-32$&$-32$&$11/2$&11&27\\
$C_3\times A_1$ &15&65&$-16$&$-16$&$7/2$&7&15\\
$E_7$, Fig.~\ref{fig:e7b} &16&80&$-34$&$-34$&$7/2$&7&24\\
$E_6$, Fig.~\ref{fig:e6b} &24&84&$-22$&$-22$&$5/2$&5&16\\
$E_6$ (GHLS) &11&55&$-22$&$-22$&$5/2$&5&16\\
$C_2\times\U(1)$ (GHLS) &8&28&$-8$&$-8$&$5/2$&5&9\\\bottomrule
\end{tabular}\end{center}\end{minipage}\par
Here $\Tr r=2(n_v-n_h)$ and $\Tr rI_3^2=n_v/2$. Substitution into $a=3(3\Tr\rsc^3-\Tr\rsc)/32$ and $c=(9\Tr\rsc^3-5\Tr\rsc)/32$ yields $24a=5n_v+n_h$, $12c=2n_v+n_h$.

\paragraph{$a$-maximization.} The ultraviolet R-symmetry is not unique: every $\rsc+\epsilon F_t$ is free of gauge anomalies, and so are the shifts by the other abelian flavor charges of Appendix~\ref{app:charges}: $q_O$ for $E_8$, $q_O$ and $q_I$ for $E_7$, $q_O$ and $q_z$ for $E_6$, $q_I$ for $C_2\times\U(1)$, and $G$ for the two-node $E_7$ quiver. The superconformal combination is the local maximum of $a=3(3\Tr R^3-\Tr R)/32$ over these shifts \cite{IW}. At $\epsilon=0$ the first derivative along $F_t$ is proportional to
\begin{equation}
 9\Tr \rsc^2F_t-\Tr F_t=\tfrac12(\Tr r-\Tr r^3)-3\Tr r^2I_3+16\Tr I_3^3-\Tr I_3 ,
\end{equation}
which vanishes by the entries of Table~\ref{tab:sums}. The second derivative is proportional to $\Tr \rsc F_t^2=-(2n_v+n_h)/6=-2c<0$. For each of these charges $X$ one finds $\Tr X=\Tr \rsc^2X=0$ and $\Tr \rsc F_tX=0$, while $\Tr \rsc X^2<0$, and the mixed traces $\Tr \rsc XY$ of two different charges vanish. Hence $a$-maximization selects $\rsc$, with no mixing.

For a simple flavor factor, $k\delta^{ab}=-2\Tr(r T^aT^b)$ with $T_{\mathrm{fund}}=1/2$ for $\SU$ and $\Sp$. The exceptional top unitary subgroups have embedding index one, giving $k=7+4+1=12$ and $5+2+1=8$. In the single-node theories the $K$ top copies of $Q$ give $-2K(-1/K-1)/2=K+1$, which is $6$ for the $\SU(5)$ Lagrangian of $E_6$; the flipper $P$ has scalar $r=1$ and does not contribute. In the two-node $E_7$ quiver the three color copies of $Q_L$, those of $Q_R$ and the two flippers $P_L$, $P_R$, all with scalar $r=0$, give $k_{\SU(7)}=6+2=8$. For the physical $\SO(3)_I$ of the $\SU(4)$ theory, $T_{\mathbf3}=2$. The four copies of $Q_\star$ and the single $P_\star$ give $-2[4(-1/4)2+(-1)2]=8$. In $E_7$ one instead evaluates $\Tr[r(q_I/2)^2]=-4$ using Table~\ref{tab:chE7}. On $\SU(2)_{\rm fake}$, the fermions in the doublets all have $r_{\rm ferm}=0$ and their $I_3$ trace with $T_{\rm fake}^2$ also vanishes. Thus $\Tr(\rsc T_{\rm fake}^2)=0$.

For the two GHLS quivers, Tables~\ref{tab:chE6} and~\ref{tab:chC2}, Eq.~\eqref{eq:ledger} gives for the two-node quiver $\Tr r=\Tr r^3=-22$ and $\Tr rI_3^2=5/2$. The top $\SU(5)$ level is $3+2+1=6$ from $Q,S,P$. The single-node quiver gives $\Tr r=\Tr r^3=-8$ and $\Tr rI_3^2=5/2$. Its $\Sp(4)$ level comes from the three color copies of $Q$, and its abelian level from those of $Q_{\star\pm}$, which have $q_I=\pm1$. This gives
\[
 k_{\Sp(4)}=-2\cdot3\,(-4/3)\tfrac12=4,\qquad
 k_I=-2\cdot6\,(-1/3)=4.
\]
The remaining odd traces in Table~\ref{tab:sums} vanish in both cases.

\clearpage
\section{Indices of the proposed quivers}\label{app:index}
Use the scalar monomial $v_i=(pq/t)^{r_i/2}t^{j_i/2}$, multiplied by all abelian flavors carried by the field. For a multiset $L$, write $\Gamma(L)=\prod_{x\in L}\Gamma_e(x;p,q)$, where
\[
 \Gamma_e(x;p,q)=\prod_{a,b\ge0}\frac{1-p^{a+1}q^{b+1}x^{-1}}{1-p^a q^b x}.
\]
We write $ZW$ for all pairwise products, $Z^{-1}$ for inverse weights, and $\wedge^2 Z$ and $\mathrm{Sym}^2Z$ for the distinct tensor slots $i<j$ and $i\le j$. The vector measure is
\begin{equation}
 d\nu_G=\frac{[(p;p)_\infty(q;q)_\infty]^{\operatorname{rk}G}}{|W_G|}
 \prod_{a=1}^{\operatorname{rk}G}\frac{dz_a}{2\pi i z_a}
 \prod_{\alpha\in\Phi(G)}\Gamma_e(z^\alpha;p,q)^{-1}.
\end{equation}
Use pole-separating contours in a convergent chamber, followed by meromorphic continuation.

For the exceptional three-node frames let $Z,H,U,F,L$ be the fundamental weights of the five spaces in Tables~\ref{tab:chE8} and~\ref{tab:chE7}; $L=\{\ell,\ell^{-1}\}$. With a comma denoting the product of gamma factors, set
\begin{align}
 {\cal K}={}&\Gamma(v_A\wedge^2 Z^{-1},v_{\Phi} ZH,v_{\widehat{\Phi}}ZH,v_Q Z^{-1}F,v_{Q_d}Z^{-1}U,v_D Z)\nonumber\\
 &{}\times\Gamma(v_S HF^{-1},v_{S_d}HU,v_PF^{-1},v_{P_d}U,v_CZL,v_{C_d}ZL,v_RF^{-1}L).
\end{align}
In each occurrence of $\mathcal K$ use the ranks and charges of the corresponding table. With $b$ the physical instanton fugacity,
\begin{align}
 {\cal I}_{E_8}&=\Gamma(t^2)\int d\nu_{\SU(7)}\,d\nu_{\Sp(4)}\,d\nu_{\SU(2)}\,{\cal K}\,\Gamma(v_{R_d}UL),\\
 {\cal I}_{E_7}&=\Gamma(tb^2,t,t/b^2)\int d\nu_{\SU(5)}\,d\nu_{\Sp(2)}\,d\nu_{\SU(2)}\,{\cal K}\,\Gamma(v_{R_d}UL).
\end{align}
In the second line $b^{q_I}$ is included in $v_i$ where appropriate. Both integrals admit a grading in which every elementary letter has positive weight, used for the full-index checks below.

For the two single-node integrals let $Z$ be the color weights, $F$ the symplectic flavor weights, and $V_I=\{b^2,1,b^{-2}\}$. Their common kernel is
\begin{equation}
 {\cal B}=\Gamma(v_A\wedge^2Z,v_S\mathrm{Sym}^2Z,v_Q Z^{-1}F,v_P F).
\end{equation}
The two prescriptions, after inserting the charges of Tables~\ref{tab:chC3} and~\ref{tab:chC5}, are
\begin{align}
 {\cal I}_{C_3\times A_1}&=\int d\nu_{\SU(4)}\,{\cal B}\,\Gamma(v_{Q_\star} Z^{-1}V_I,v_C Z,v_{P_\star} V_I),\\
 {\cal I}_{C_5}&=\int d\nu_{\SU(6)}\,{\cal B}\,\Gamma(v_{Q_{\star0}} Z^{-1},v_{Q_{\star+}}Z^{-1},v_\sigma).
\end{align}
Here the triplet weights are supplied by $V_I$ alone. The singlets in these formulas are essential. Dropping $P_\star$ in the first line removes the three instanton moments already at order $q$.

For the two-node GHLS quiver of Fig.~\ref{fig:e6}, let $Z,H,F$ be the fundamental weights of $\SU(3)$, $\Sp(2)$ and $\SU(5)$. The following integral keeps the nonabelian flavors and sets the two physical abelian fugacities to one. Its abelian charges are those of Table~\ref{tab:chE6}. With $v_i=(pq/t)^{r_i/2}t^{j_i/2}$,
\begin{align}
 {\cal I}_{E_6}^{\rm GHLS}={}&\int d\nu_{\SU(3)}\,d\nu_{\Sp(2)}
 \ \Gamma(v_A\wedge^2 Z^{-1},v_{\Phi} ZH,v_{\widehat{\Phi}}ZH,v_Q Z^{-1}F,v_{Q_d}Z^{-1},v_D Z)\nonumber\\
 &\hspace{18mm}\times\Gamma(v_S HF^{-1},v_{S_d}H,v_P F^{-1},v_{P_d},v_m).
\end{align}
For Argyres--Wittig take $F$ to be the weights of the $\mathbf4$ of $\Sp(4)$ and $V_I=\{b,b^{-1}\}$ the weights of the $\SO(2)_I$ vector. The fully flavored integral is
\begin{equation}
 {\cal I}_{\rm AW}=\int d\nu_{\SU(3)}
 \ \Gamma(v_A\wedge^2Z,v_S\mathrm{Sym}^2Z,v_Q Z^{-1}F,
                v_{Q_\star} Z^{-1}V_I,v_\phi).
\end{equation}
For the two-node quiver of Fig.~\ref{fig:e7b} let $Z_L$, $Z_R$ be the weights of the two $\SU(3)$ factors, $F$ those of $\SU(7)$, and $g$ the fugacity of $G$. With the charges of Table~\ref{tab:chE7b},
\begin{align}
 {\cal I}_{E_7}^{\rm two\text{-}node}={}&\int d\nu_{\SU(3)}\,d\nu_{\SU(3)}
 \ \Gamma(v_{\widehat{\Phi}}Z_LZ_R,v_{\Phi}Z_LZ_R,v_Cg^7Z_L,v_Cg^{-7}Z_R)\nonumber\\
 &\hspace{18mm}\times\Gamma(v_Qg^{-1}Z_L^{-1}F,v_QgZ_R^{-1}F^{-1},v_Pg^{-6}F^{-1},v_Pg^6F).
\end{align}
The integral for Fig.~\ref{fig:e6b} is ${\cal I}_{C_5}$ with $\SU(5)$, $\Sp(8)$ and the charges of Table~\ref{tab:chE6b}.

\section{An exact Higgs-limit character for the \texorpdfstring{$E_8$}{E8} candidate}\label{sec:higgs}
This calculation keeps the complete $\SU(8)\times\U(1)_O$ torus, of the same rank as $E_8$. Take $p,q\to0$, $t=\tau^2$ fixed in the integral for Fig.~\ref{fig:e8}. Only an $r=0$ scalar and the conjugate letter of an $r=2$ chiral can survive. In particular all elementary chirals carrying $\SU(2)_{\rm fake}$ doublet flavor have $r=1$ and drop out of this limit. Independence of the $\SU(2)_{\rm fake}$ fugacity here alone gives no test of their cancellation in the full index.

For compactness let $z,h,u,f$ now denote fundamental characters of the three gauged groups and of $\SU(8)$, respectively. A bar denotes the dual character and $s$ tracks $O$. In the table a row with entries $g,m,\chi$ contributes $\tau^{g/7}s^{m/7}\chi$ to the single-letter sum. Gauge-center neutrality restores integral charges in the projected result.
\par\noindent\begin{minipage}{\linewidth}\begin{center}\small
\begin{tabular}{@{}lrrl@{\hspace{12mm}}lrrl@{}}\toprule
Letter&$g$&$m$&$\chi$ & Letter&$g$&$m$&$\chi$\\\midrule
$A$&4&$-8$&$\wedge^2\bar z$ & $S$&7&$-7$&$h\bar f$\\
$\bar\psi_{\Phi}$&9&$-4$&$-\bar z h$ & $\bar\psi_{S_d}$&14&0&$-hu$\\
$\widehat{\Phi}$&5&4&$zh$ & $P$&28&21&$\bar f$\\
$Q$&2&3&$\bar z f$ & $P_d$&21&28&$u$\\
$Q_d$&9&$-4$&$\bar z u$ & $M$&28&0&$1$\\\bottomrule
\end{tabular}\end{center}\end{minipage}\par
The omitted conjugate $D$ letter has $g=30$ and cannot enter through $g=28$. Apply the plethystic exponential to the single-letter sum, with each signed Adams operation $\psi_d$ raising torus monomials to the $d$th power while keeping the fermionic minus sign. Then project independently with the three ordinary Haar measures. For a signed character $\chi$, the order-$m$ polynomial from one species is
\[
 \sum_{\lambda\vdash m}\frac{1}{z_\lambda}\prod_{d\in\lambda}\psi_d(\chi),
 \qquad z_\lambda=\prod_{j} j^{m_j}m_j! .
\]
Here $m_j$ is the multiplicity of $j$ in $\lambda$. The symplectic Haar projection of fundamental power sums uses the $\mathrm{GL}/\Sp$ restriction rule. For $\SU(7)$ the coefficient of a determinant power is the singlet. For the unintegrated top $\SU(8)$ we keep every highest weight, removing determinant shifts. This gives eight distinct pairs of highest weight and $O$ charge at $\tau^2$ and 41 such pairs at $\tau^4$. At $\tau^2$ the odd exterior powers $\wedge^i f$ carry $O=i-4$. There are no other nonzero grades through $\tau^4$.

We can obtain the same Higgs-branch character directly from $E_8$ representation theory using the vector and two spinor characters of $\mathfrak{so}(16)$. Write $V=sf+s^{-1}\bar f$, $S_{\rm odd}=\sum_{i\ {\rm odd}}s^{i-4}\wedge^i f$, and define $S_{\rm even}$ similarly. Restricted to this torus, the adjoint is $D=\wedge^2 V+S_{\rm odd}$. Use the branching $\mathbf{3875}=\mathbf{135}+\mathbf{1820}+\mathbf{1920}$ and the Clifford multiplication map $V\otimes S_{\rm even}\to S_{\rm odd}$. The expected quartic coefficient is
\begin{equation}
 \mathrm{Sym}^2D-\mathrm{Sym}^2V-\wedge^4V-V S_{\rm even}+S_{\rm odd}.
\end{equation}
It matches the Haar result for every one of the $\SU(8)\times\U(1)_O$ coefficients. This is the minimal-orbit character of Ref.~\cite{OneInst}. At the identity the subtraction reads $30876-1-3875=27000$. This is an equality of signed characters through the stated degree. It does not derive an operator equation in the microscopic quantum ring.

\section{Schur indices}\label{sec:schur}
Set $t=q$ and $p=q^by$ in the integrals, with $b>0$ and $y$ a formal variable. A scalar of charges $(r,j)$ gives the letter $q^{br/2+j/2}y^{r/2}$ and its conjugate fermion the letter $-q^{b(1-r/2)+1-j/2}y^{1-r/2}$, both with the derivative factor $1/[(1-q^by)(1-q)]$. The vector multiplet contributes $-[q^by/(1-q^by)+q/(1-q)]\chi_{\rm adj}$. For a suitable $b$ all degrees are positive, so each order in $q$ is a finite computation. We expand one species at a time in signed power sums and project with the Haar measure of each gauge factor, using the Cauchy and Littlewood identities for large symmetric powers of fundamentals and of two-index tensors. Supersymmetry enhancement requires the coefficients of all nonzero powers of $y$ to cancel. Table~\ref{tab:schur6} gives selected coefficients of $y^0$ at unit flavor fugacities. For each of the eight quivers we keep $y$ formal through $q^8$ for the first choice of $b$ in the table \cite{companion}. Varying $b$ changes the order at which individual letters contribute and provides a further check of the cancellations.

\par\noindent\begin{minipage}{\linewidth}\begin{center}\small
\tcap{tab:schur6}{Schur coefficients at unit flavor fugacities. All nonconstant powers of $y$ cancel and the series agree with the SCFT indices through $q^8$ for the first $b$ in each row \cite{companion}. The last column gives the coefficient at that order. The other values of $b$ were tested at lower orders.}
\setlength{\tabcolsep}{4.2pt}
\begin{tabular}{@{}lcrrrrrr@{}}\toprule
SCFT & $b$ & $[q]$ & $[q^{3/2}]$ & $[q^2]$ & $[q^{5/2}]$ & $[q^3]$ & $[q^8]$\\\midrule
$E_8$ & $2,\,5$ & 248 & 0 & 27249 & 0 & 1821002 & 40655908880933\\
$E_7$, Fig.~\ref{fig:e7} & $2,\,3,\,6$ & 133 & 0 & 7505 & 0 & 254885 & 234433785700\\
$E_7$, Fig.~\ref{fig:e7b} & $2,\,1$ & 133 & 0 & 7505 & 0 & 254885 & 234433785700\\
$C_5$ & $2$ & 55 & 132 & 1552 & 5984 & 34695 & 12951064119\\
$C_3\times A_1$ & $1,\,2$ & 24 & 42 & 310 & 802 & 3284 & 40897952\\
$E_6$, Fig.~\ref{fig:e6b} & $2$ & 78 & 0 & 2509 & 0 & 49270 & 4204567965\\
$E_6$, GHLS & $2,\,3,\,6$ & 78 & 0 & 2509 & 0 & 49270 & 4204567965\\
$C_2\times\U(1)$, GHLS & $1$ & 11 & 10 & 72 & 90 & 391 & 283458\\\bottomrule
\end{tabular}\end{center}\end{minipage}\par
The infrared series come from the class-S realizations of the six SCFTs listed in Ref.~\cite{companion}, evaluated with the TQFT wave functions of Refs.~\cite{GRRY,LPR,BeemPeelaers}. For the twisted fixtures we divide by the free half-hypermultiplets of the realization, $\mathrm{PE}[h\sqrt q/(1-q)]$ with $h=6$ for $C_5$ and $h=4$ for $C_3\times A_1$. For $C_5$ and $C_3\times A_1$ we also compared, at $p=q^2$, with two other realizations: the $D_4$ fixture with punctures $[3,2,2,1]$, $[3,2,2,1]$, $[2,2,1^4]$, which contains the $C_5$ SCFT together with three free hypermultiplets \cite[Sec.~3.3.2]{CDtinkerD}, through $q^6$, and the twisted $A_3$ fixture for $C_3\times A_1$ after dividing out one free hypermultiplet \cite{CDT,Beratto}, through $q^7$. For the three MN theories the affine chiral-algebra characters \cite{MLDE} give the same series. The $q^2$ coefficient of $E_8$ receives derivative and stress-tensor contributions, which accounts for the difference from the Higgs-limit count $27000$.

\paragraph{The fake SU(2).} In the two three-node quivers we also keep the $\SU(2)_{\rm fake}$ fugacity $\ell$ formal and set the other flavor fugacities to one. At $b=2$, keeping both $y$ and $\ell$ formal, all terms with a nonzero power of either variable cancel through $q^6$ \cite{companion}.

\paragraph{Flavor characters.} In the single-node quivers of Figs.~\ref{fig:c5} and~\ref{fig:c3} and in the GHLS quiver for Argyres--Wittig we keep all the flavor fugacities. Let $\omega_j$ be the primitive part of $\wedge^j$ of the symplectic fundamental, and $z$ the fugacity of the instanton factor. The coefficient of $q^{3/2}$ is $\chi_{\omega_5}$ for $C_5$, of dimension $132$, $\chi_{\omega_3}(z^2+1+z^{-2})$ for $C_3\times A_1$, of dimension $42$, and $\chi_{\omega_2}(z+z^{-1})$ for $C_2\times\U(1)$, of dimension $10$. For $C_5$ the coefficient of $q^2$ is
\begin{equation}
 \chi_{\mathbf{55}}+\chi_{\mathrm{Sym}^2\mathbf{55}}+1-\chi_{\mathbf{44}},
 \label{eq:c5q2}
\end{equation}
that is $\chi_{\rm adj}+\chi_{\mathrm{Sym}^2{\rm adj}}+1-\chi_{\omega_2}$. Both are equalities of signed characters, computed by Haar projection with all the $\mathfrak{usp}(10)$ weights kept. The first two terms of Eq.~\eqref{eq:c5q2} are the derivatives and the products of the moment maps. The $\mathbf{44}$ is removed by the quadratic null relation $J^2|_{\mathbf{44}}=0$ of the chiral algebra of this SCFT \cite{BDMMR}, the analog of the Joseph relations of $E_8$. The extra singlet is the stress tensor $T$, which is independent of the Sugawara tensor.

\paragraph{Stress tensor and Sugawara tensor.} The 4d/2d dictionary \cite{BLLPRR} gives $k_{2d}=-k/2$ and $c_{2d}=-12c$. For $C_5$, $k_{2d}=-\tfrac72$ and $c_{2d}=-49$, while the Sugawara tensor of $\mathfrak{usp}(10)$, with $h^\vee=6$, has $c_{\rm Sug}=k_{2d}\dim\mathfrak g/(k_{2d}+h^\vee)=-77$. The difference, $28$, accounts for the extra singlet at order $q^2$: $T-T_{\rm Sug}$ is a Virasoro field of central charge $28$ that commutes with the currents \cite{Beem}. For $C_3\times A_1$ and $C_2\times\U(1)$, instead, $c_{2d}=-29$ and $-19$ equal the Sugawara values of the full flavor algebras, $-35+6$ for $\mathfrak{usp}(6)_{-5/2}\oplus\mathfrak{su}(2)_{-4}$ and $-20+1$ for $\mathfrak{usp}(4)_{-2}\oplus\mathfrak u(1)$. For a reductive flavor algebra, $c_{2d}=c_{\rm Sug}$ implies that the stress tensor is the total Sugawara tensor \cite{Beem}, so the stress tensors of these two theories are Sugawara, in agreement with the chiral algebras of Ref.~\cite{BDMMR}. In the companion paper the difference $c_{2d}-c_{\rm Sug}=28$ is found for the whole family of $C_5$ at every rank \cite{companion}.

\section{Away from the Schur limit}\label{app:full}
For the full index use $p=x^3s$, $q=x^3/s$ and $t=x^4/v$. A moment map sits at $x^4/v$ and a Coulomb primary contributes $x^{2\Delta}v^\Delta$. The direct $E_7$ Haar integral agrees with the reconstruction from conformal gauging \cite{oldE7,AW} through $x^{20}$ at three choices of physical and angular holonomies over $\mathbb F_{1000000007}$; two use a nontrivial $\SU(2)_{\rm fake}$ fugacity. For $E_8$ a regular grading is $p=\xi^3s$, $q=\xi^3/s$, $t=\xi^2/v$. The direct comparison extends through $\xi^{14}$ at one flavored point. In the first grading, conformal gaugings of the $E_8$ SCFT \cite{AW} give its index through $x^{20}$. The comparison with the UV integral uses the $\xi$ grading above. A full-index comparison through $x^{20}$, against the index of Ref.~\cite{GRRYE6}, was also carried out for the two-node GHLS $E_6$ frame of Fig.~\ref{fig:e6}.

For the two-node quiver of Fig.~\ref{fig:e7b}, in the same grading and with all the fugacities of $\SU(7)\times\U(1)_G$ kept, the Haar integral of Appendix~\ref{app:index} agrees through $x^{11}$ with the $E_7$ index of Ref.~\cite[Eq.~(3.18)]{oldE7}, as an identity of characters with $s$ and $v$ formal. For the $\SU(5)$ quiver of Fig.~\ref{fig:e6b} the field $Q_{\star+}$ has $\rsc=-\tfrac8{15}$, and we use $p=\xi^3s$, $q=\xi^3/s$, $t=\xi^2/v$, in which a scalar has weight $\xi^{2r+j}v^{(r-j)/2}$ and every letter has positive degree. At unit flavor fugacities the $\SU(5)$ integral and the integral of the GHLS quiver for $E_6$ agree through $\xi^{24}$, in all $252$ nonzero monomials. The sign flip $\kappa$ of $Q_{\star0}$, $Q_{\star+}$ and $P$ is a non-anomalous symmetry of $W$, even on the $\mathbf{36}$ mesons and odd on the $\mathbf{42}$ baryons: it realizes on the moment maps the outer involution of $\mathfrak e_6$ whose fixed subalgebra is $\mathfrak{usp}(8)$. In the same grading $\kappa$ can be inserted in the $\SU(5)$ integral; it agrees through $\xi^{24}$, after $v\to-v$, with the integral of the mass-deformed two-node quiver of Ref.~\cite{companion} at rank one with the exchange of the two nodes inserted. In the Higgs limit the $\SU(5)$ integral reproduces the dimensions of the graded components of the minimal nilpotent orbit of $E_6$ through degree $12$.

For a second full-index test take $p=xy$, $q=x/y$, $t=x^{2h}v$, with $h=2/5$ for $E_7$ and $1/3$ for $E_8$. In these gradings all elementary letters of both integrals have positive grade. We Haar-project the two three-node quivers, retaining the $\SU(2)_{\rm fake}$ weight as a formal Laurent exponent and, in $E_7$, the independent physical instanton weight as well. Through $x^3$ every nonzero $\SU(2)_{\rm fake}$ weight cancels at the sampled remaining torus points over $\mathbb F_{1000000007}$. In $E_7$ this happens separately at each physical instanton weight. Unlike the Higgs limit of Appendix~\ref{sec:higgs}, the full integral contains $\SU(2)_{\rm fake}$-charged letters of both signs. The physical central lift in $\mathrm{Spin}(16)$ instead changes the $E_8$ Schur coefficients at $(q,q^2,q^3)$ from $(248,27249,1821002)$ to $(-8,113,-694)$.

For the two symplectic-flavor theories another instructive test is the even-color $\Pf A$. In the $C_3\times A_1$ frame, marking the scalar letter $A$ by $a$ and its conjugate by $a^{-1}$ gives $a^2-1$ in the full flavor and spin character at $x^7v^2$. The tag is only a way to resolve this coefficient; $\Pf A$ cancels at $a=1$. The signed index leaves its individual fate in the quantum chiral ring open.

\paragraph{Coulomb limit of $E_8$.} In the Coulomb limit $\eta=pq/t$ is kept fixed and $p,q,t\to0$. The field $D$ of Fig.~\ref{fig:e8} has $2I_3=-\tfrac{16}{7}$, so the limit cannot be taken letter by letter. We write $U=\eta^{1/2}$ and $V=t^{1/14}$ and give the monomial $U^aV^b$ the degree $9a+b$, which is positive for every letter. We expand the integrand, project with the Haar measures of the three gauge groups, and keep the angular fugacity formal. Through $a=12$, that is $\Delta=6$, all terms with negative powers of $V$ cancel after the projection, and the terms with $V^0$ give
\begin{equation}
 \mathcal I_{\rm C}=1+\eta^6+O(\eta^{13/2}) .
\end{equation}
The coefficients of $\eta^4$ and of all half-integer powers vanish, and the term $\eta^6$ has spin zero. The net contribution at $\Delta=4$ vanishes although the gauge invariant $\epsilon_cDC^2(\Phi\Phi)(\widehat{\Phi}\widehat{\Phi})$ has this dimension. It is a Coulomb branch generator of the rank-two theory $\mathcal T_2[D_8A_1]$ from which Fig.~\ref{fig:e8} follows \cite{companion}, and the microscopic relation that removes it remains open. For the $E_8$ SCFT $\mathcal I_{\rm C}=1/(1-\eta^6)$, whose term $\eta^{12}$ lies beyond the order reached. We repeated the computation at the $\SU(8)$ holonomy $\mathrm{diag}(1,1,1,1,-1,-1,-1,-1)$, with $\U(1)_O$ and $\SU(2)_{\rm fake}$ at the identity. The Coulomb coefficients do not change, while the coefficients of $t$ and $t^2$ at $\eta^0$, extracted from the same expansion, change from $248$ and $27000$ to $-8$ and $120$.

\paragraph{The correction to the Imamura--Murayama index.} We keep the eight physical flavor fugacities of $E_8$ and the spin fugacity $s$ formal in the integral of Fig.~\ref{fig:e8}, with the $\SU(2)_{\rm fake}$ fugacity set to one. In the grading $p=x^3s$, $q=x^3/s$, $t=x^4/v$ we find
\begin{equation}
 [x^{10}v^{-1}]\,\mathcal I_{E_8}=(1+\chi_{\mathbf{248}})(s^2+s^{-2})+2-\chi_{\mathbf{27000}}-\chi_{\mathbf{30380}} ,
\end{equation}
where the $E_8$ characters are identified by comparing the highest weights of $\SU(8)$ at each value of the $\U(1)_O$ charge. At unit flavor fugacities this is $249(s^2+s^{-2})-57378$. Imamura and Murayama computed the index of the MN theories holographically, including D3-branes wrapped once, and left this coefficient undetermined for $E_8$ \cite[Table~4]{IM}. With $q_{\rm IM}=x^2$ and $u_z=v$, our result differs from their expression \cite[Eq.~(38)]{IM} by
\begin{equation}
 [q_{\rm IM}^5u_z^{-1}]\,(\mathcal I_{E_8}-\mathcal I_{\rm IM})=-1-\chi^F_4 ,
\end{equation}
where $\chi^F_4$ is the spin-two character of $\SU(2)_F$ of Ref.~\cite{IM}, which rotates the two complex directions of the 7-brane transverse to the D3-branes. Ref.~\cite[Eq.~(40)]{IM} showed that the $\chi^F_4$ term in the holographic approximation must cancel for all three MN theories. The additional singlet in the $E_8$ correction agrees with what they found for $E_6$ and $E_7$. The same coefficient contains the term that Ref.~\cite{Song} relates to the vanishing of the multiplet $\hat{\mathcal C}_{1(0,0)}$ in the operator product of the stress tensor with the flavor current, proposed there for $E_8$ by universality.
\clearpage
\section{Reduction to three dimensions}\label{app:F}
On a circle the $\SU$ and $\Sp$ gauge nodes generate monopole superpotentials \cite{ARSW}. We vary the trial R-symmetry $R_{3d}+\sum_i\epsilon_i F_i$ over the abelian flavor charges of Appendix~\ref{app:charges}. Enhancement to $\mathcal N=4$ predicts $R_{3d}=r/2+I_3$, so that Higgs branch operators have half their 4d dimensions. For all eight quivers the round-sphere free energy $F=-\log|Z_{S^3}|$ has a local maximum at $\epsilon_i=0$, as required by $F$-maximization \cite{Jafferis,CDFKS}.

\par\noindent\begin{minipage}{\linewidth}\begin{center}\small
\tcap{tab:F}{Sphere free energies at $R_{3d}$, with trivial holonomies and zero real masses. We integrated each quiver separately. For the MN theories the last column gives the exact mirror value.}
\begin{tabular}{@{}lcll@{}}\toprule
SCFT & Figures & $F$ (numerical) & $F$ (mirror)\\\midrule
$E_8$ & \ref{fig:e8} & $30.314376$ & $\log(4658179125600\,\pi)$\\
$E_7$ & \ref{fig:e7}, \ref{fig:e7b} & $18.159096$ & $\log(24504480\,\pi)$\\
$E_6$ & \ref{fig:e6b}, \ref{fig:e6} & $12.067787$ & $\log(55440\,\pi)$\\
$C_5$ & \ref{fig:c5} & $19.991098$ & \textemdash\\
$C_3\times A_1$ & \ref{fig:c3} & $10.793173$ & \textemdash\\
$C_2\times\U(1)$ & \ref{fig:c2} & $6.048209$ & \textemdash\\\bottomrule
\end{tabular}
\end{center}\end{minipage}\par

\paragraph{Contour.} We use the localization integral of Ref.~\cite{Jafferis}, with $Z_{\rm ch}(\Delta)Z_{\rm ch}(2-\Delta)=1$. Three quivers require continuation from positive trial charges. In Figs.~\ref{fig:c5} and~\ref{fig:e6b} the charge of $Q_{\star+}$ is $-1/K$ at the extremum, with $K=6,5$ respectively. As $\Delta_{Q_{\star+}}$ crosses zero, the poles at $\sigma_a=i\Delta_{Q_{\star+}}$ cross the real contour. Write $Z=Z_\sigma I_{\mathbb R}+\mathcal R$, with $Z_\sigma$ the determinant of the flipper $\sigma$, $I_{\mathbb R}$ the remaining real integral and $\mathcal R$ the sum of residues. Double residues vanish by the Vandermonde factor. In each residue the determinants of $Q_{\star+}SQ_{\star+}$ and $\sigma$ cancel. For mixing $uF_t$, $Z_\sigma=Z_{\rm ch}(2+2u)$ vanishes at $u=0$ but $Z_\sigma'(0)=-4\pi$. Thus only $\mathcal R$ enters $F(0)$, while both terms enter its derivatives.

For $E_8$ the charge of $D$ is $-1/7$. Its residues break $\SU(7)$ to $\SU(6)$, and the factors of $QD$ and $P$ cancel. The eight zeros of the flippers $P$ suppress the real-axis term through second order. The pole of $R_d$ at $R_{3d}=0$ pinches with the zero of $M$, localizing the Coulomb parameter of the bottom $\SU(2)$ node at the real mass of $\SU(2)_{\rm fake}$.

\paragraph{Local maximum.} We computed gradients and Hessians by finite differences. At zero mixing the gradients vanish within numerical error and all eight Hessians are negative definite. For seven quivers two independent implementations agree. We used one for $E_8$. For Figs.~\ref{fig:e7b} and~\ref{fig:e6b} we also differentiated the integrands before integration, using the gaps between ordered eigenvalues as coordinates. Restricting the span of each set of eigenvalues to six, we found the same results to the precision quoted below at grid spacings $0.05$ and $0.04$. In Fig.~\ref{fig:e7b}, with mixing $u F_t+wG$, the Hessian is $\operatorname{diag}(-50.18413,-785.41273)$ to the precision shown. Interchanging the nodes sends $w\to-w$. In Fig.~\ref{fig:e6b}, $\mathcal R'(0)\simeq-5.69357\times10^{-7}$ cancels the real-axis contribution to $Z'(0)$ and $F''(0)\simeq-32.94923$. In both quivers the numerical gradients are below $10^{-8}$ in magnitude. A third $E_6$ Lagrangian in Ref.~\cite{companion}, with gauge group $\SU(3)\times\SU(3)$, reproduces both $F(0)$ and the curvature along $F_t$ of Fig.~\ref{fig:e6b}.

\paragraph{Mirrors.} We integrated the affine magnetic quivers of Figs.~\ref{fig:e8}, \ref{fig:e7} and~\ref{fig:e6}, the 3d mirrors of the MN theories \cite{IS96,BTX}, evaluating the $T_\rho[\SU(N)]$ legs in closed form \cite{BP}. The relative deviations in $|Z_{S^3}|$ are $2\times10^{-10}$ for Fig.~\ref{fig:e8}, $10^{-12}$ for Fig.~\ref{fig:e7}, $10^{-15}$ for Fig.~\ref{fig:e6} and below $10^{-11}$ for Figs.~\ref{fig:e7b} and~\ref{fig:e6b} upon grid refinement. The exact values in Table~\ref{tab:F} also follow from the high-temperature limit of the Schur index \cite{GY,Ardehali}. Its hypergeometric form \cite{MLDE} gives $Z_{S^3}=\Gamma(m+1)\Gamma(m)/[432^m\,\Gamma(m+\frac16)\Gamma(m+\frac56)]$ with $m=h^\vee/6=5,3,2$.

\section{A candidate for the second supercurrent}\label{sec:supercurrent}
We normalize the vector superfields so that $\bar D^2\nabla_\alpha\varphi=\mathcal W_\alpha\cdot\varphi$ for a chiral superfield $\varphi$, with $\mathcal W_\alpha$ acting in the representation of $\varphi$, and the kinetic terms so that the equations of motion read $\bar D^2\bar\varphi=\partial W/\partial\varphi$. For the antisymmetric tensor of the single-node quivers this means $\bar D^2\bar A_{ac}=\partial W/\partial A^{ac}$. Other normalizations rescale the second term of Eqs.~\eqref{eq:Korth} and~\eqref{eq:Ktw}.

\paragraph{Quivers with a symplectic node.} The product $Q_i\widehat{\Phi}$ is chiral, so
\begin{equation}
 \bar D^2\Big[\sum_i (Q_i\widehat{\Phi})\nabla_\alpha S_i\Big]=\sum_i (Q_i\widehat{\Phi})\,\mathcal W^{\Sp}_\alpha S_i .
\end{equation}
The second term of Eq.~\eqref{eq:Korth} has the form $\bar\Phi\cdot\delta_\alpha \Phi$ with $\delta_\alpha \Phi=-\widehat{\Phi}\mathcal W^{\Sp}_\alpha$, which is chiral, hence $\bar D^2(\bar\Phi\cdot\delta_\alpha \Phi)=(\partial_{\Phi}W)\cdot\delta_\alpha \Phi$. In Figs.~\ref{fig:e8}, \ref{fig:e7} and~\ref{fig:e6} the field $\Phi$ enters the superpotential only through $A\,\widehat{\Phi}\Phi$ and $Q\Phi S$. The first term gives $\tr\big(\widehat{\Phi}^{\tens}A\widehat{\Phi}\,J\mathcal W^{\Sp}_\alpha\big)$, where we write the symplectic form $J$ explicitly, which vanishes because $\widehat{\Phi}^{\tens}A\widehat{\Phi}$ is antisymmetric and $J\mathcal W^{\Sp}_\alpha$ is symmetric. The second gives $-\sum_i(Q_i\widehat{\Phi})\mathcal W^{\Sp}_\alpha S_i$, so $\bar D^2K_\alpha=0$. The variation $\delta_\alpha \Phi$ does not depend on $\Phi$, so the generalized Konishi anomaly \cite{CDSW} of $\bar\Phi\cdot\delta_\alpha \Phi$ vanishes. The scalar $\sum_i(Q_i\widehat{\Phi})S_i$ is the moment map of $\U(1)_O$, and $K_\alpha$ differs from its descendant $D_\alpha\sum_i(Q_i\widehat{\Phi})S_i$.

\paragraph{Single-node quivers.} In Figs.~\ref{fig:c5}, \ref{fig:c3}, \ref{fig:e6b} and~\ref{fig:c2} the candidate is
\begin{equation}
  K_\alpha=J^{ij}S^{ab}Q_{ai}\nabla_\alpha Q_{bj}+\bar A_{ac}\,S^{ab}(\mathcal W_\alpha)^{c}{}_{b},
  \label{eq:Ktw}
\end{equation}
with $\mathcal W_\alpha$ the field strength of the color node. Like Eq.~\eqref{eq:Korth}, it is a singlet of the gauge and manifest flavor groups with $(r,2I_3)=(-1,1)$. The tensor $A$ enters the superpotential only through $AQQJ$, so $\partial W/\partial A^{ac}=J^{ij}Q_{ai}Q_{cj}$, while
\begin{equation}
 \bar D^2\big[J^{ij}S^{ab}Q_{ai}\nabla_\alpha Q_{bj}\big]=-J^{ij}S^{ab}Q_{ai}Q_{cj}(\mathcal W_\alpha)^{c}{}_{b},
\end{equation}
and the two terms of Eq.~\eqref{eq:Ktw} cancel. The scalar $J^{ij}S^{ab}Q_{ai}Q_{bj}$ vanishes identically, since $S$ is symmetric and $J$ is antisymmetric. Hence $K_\alpha$ is not the descendant of a chiral singlet.

\paragraph{Charges.} The gaugino superfield has $(r,2I_3)=(1,1)$ and $\nabla_\alpha$ has $(-1,-1)$. With the charges of Appendix~\ref{app:charges} every term of Eqs.~\eqref{eq:Korth} and~\eqref{eq:Ktw} has $(r,2I_3)=(-1,1)$ and is neutral under the abelian flavor symmetries and under $\SU(2)_{\rm fake}$. We also checked both cancellations at random field values for several ranks.

\paragraph{Index.} The $\mathcal N=2$ stress tensor multiplet contributes $(t-pq)(p+q-pq/t)=-pq+t(p+q)+\dots$ to the reduced index $\mathcal I_{\rm red}=(1-p)(1-q)(\mathcal I-1)$, where the dots are terms of higher order in $p$ and $q$, and a flavor current multiplet contributes $t-pq$. The term $t(p+q)$ is the contribution of the multiplet of the second supercurrent \cite{Evtikhiev}. In the grading $p=x^3s$, $q=x^3/s$, $t=x^4/v$ it sits at $x^7(s+s^{-1})/v$. The gauge integrals give the following coefficients.
\par\smallskip\noindent\begin{minipage}{\linewidth}\begin{center}\small
\begin{tabular}{@{}lrrr@{}}\toprule
 & $[t]$ & $[pq]$ & $[t(p+q)]$\\\midrule
$E_8$ &248&$-249$&1\\
$E_7$, Fig.~\ref{fig:e7} &133&$-134$&1\\
$E_7$, Fig.~\ref{fig:e7b} &133&$-134$&1\\
$E_6$, Fig.~\ref{fig:e6b} &78&$-79$&1\\
$E_6$, GHLS &78&$-79$&1\\
$C_5$ &55&$-56$&1\\
$C_3\times A_1$ &24&$-25$&1\\
$C_2\times\U(1)$ &11&$-12$&1\\\bottomrule
\end{tabular}\end{center}\end{minipage}\par\medskip
With flavor fugacities the coefficient of $t$ is the adjoint character of the infrared flavor algebra, the coefficient of $pq$ is minus that character minus one, and the coefficient of $t(p+q)$ is a singlet. The extra unit at order $pq$ is the current of $\U(1)_t$. No current of $\SU(2)_{\rm fake}$ appears. In the companion paper \cite{companion} the same count, restricted to flavor singlets, gives one in all eleven families at arbitrary rank.

\paragraph{The two-node quiver.} In Fig.~\ref{fig:e7b} take $Q_L^i$ as color rows and $Q_{R,i}$ as color columns, and normalize the baryonic term as $\cof(\widehat{\Phi}):\Phi$, the derivative of $\det \widehat{\Phi}$ along $\Phi$. The candidate is
\begin{equation}
 K^{\rm two}_\alpha=\sum_i\big[(\nabla_\alpha Q_L^i)\widehat{\Phi}Q_{R,i}-Q_L^i\widehat{\Phi}(\nabla_\alpha Q_{R,i})\big]+\bar\Phi:\big(\mathcal W_{L\alpha}\widehat{\Phi}-\widehat{\Phi}\,\mathcal W_{R\alpha}^{\tens}\big),
\end{equation}
where the colon contracts both color indices. The color actions on $Q_L$ and $Q_R$ are $-Q_L\mathcal W_L$ and $-\mathcal W_R^{\tens}Q_R$, and $\bar D^2\bar\Phi=\partial_{\Phi}W$, with $(\partial_{\Phi}W):Z=\sum_iQ_L^iZQ_{R,i}+\cof(\widehat{\Phi}):Z$. The first term cancels the divergence of the first sum, and the second leaves $\cof(\widehat{\Phi}):(\mathcal W_L\widehat{\Phi})=\det \widehat{\Phi}\,\tr\mathcal W_L=0$ and $\cof(\widehat{\Phi}):(\widehat{\Phi}\mathcal W_R^{\tens})=\det \widehat{\Phi}\,\tr\mathcal W_R=0$. The variation $\delta_\alpha \Phi=\mathcal W_{L\alpha}\widehat{\Phi}-\widehat{\Phi}\mathcal W^{\tens}_{R\alpha}$ does not depend on $\Phi$, so its generalized Konishi anomaly vanishes. The operator is odd under the exchange $\tau$ of the two nodes, which transposes $\widehat{\Phi}$ and $\Phi$ and exchanges $Q_L$ and $Q_R$, while the singlet moment map $\det \widehat{\Phi}$ is even. With $\tau$ inserted in the index, the coefficient of $pt$ in $\mathcal I_{\rm red}$ changes from $134-133=+1$ to $6-7=-1$, the sign of a $\tau$-odd multiplet.

\paragraph{Status.} The identity $\bar D^2K_\alpha=0$ is classical and holds on shell. It shows that the ultraviolet theory has an operator with the quantum numbers and the shortening of the bottom component of the multiplet of the second supercurrent. Supersymmetry enhancement requires in addition that the renormalized operator has a nonvanishing primary component at the fixed point. The index supports this through the term $t(p+q)$.

\clearpage
\section{The flow from \texorpdfstring{$E_7$}{E7} to \texorpdfstring{$\mathcal N=2$}{N=2} SU(2) with six flavors}\label{sec:e7flow}
The mass for the Cartan of $\SU(2)_I$, $\delta W=-mM_0$, is linear in an elementary field, but it has no classical supersymmetric vacuum in Fig.~\ref{fig:e7}. Its F-term requires $R_d(Q_dC)=m$, while the $M_+$ equation makes $R_d$ a rank-one tensor. Contracting the $C_d$ equation with $C$ gives $A(CC)+R_d(Q_dC)=0$, and for rank-one $R_d$ the same equation forces $A(CC)=0$. The flow to $\SU(2)$ with six flavors must therefore involve the quantum dynamics of the gauge nodes. Since all roots of $E_7$ are conjugate, the same infrared deformation has other representatives, which differ in the ultraviolet. By the operator map of Fig.~\ref{fig:e7}, the flipper $P_6$ and the baryon $\epsilon_cA^2Q^{i=6}$, with $i=6$ a flavor index, are moment maps of opposite roots $\pm\alpha$ of $E_7$: they have $q_I=\pm1$, $q_O=\pm2$ and opposite $\SU(6)$ weights. The element $\mu E_\alpha+\nu E_{-\alpha}$ with $\mu\nu\neq0$ is semisimple and conjugate to the Cartan of $\SU(2)_I$, so the deformation $\delta W=\mu P_6+\nu\,\epsilon_cA^2Q^6$ flows to the same infrared theory as $-mM_0$, with $m^2\propto\mu\nu$. This identification is the only place where we use the enhancement to $E_7$. We follow this deformation through a Higgsing, two dualities and a quantum-deformed moduli space. We keep track of holomorphic data only, and we set $\mu$, $\nu$, all coefficients of the superpotentials and the strong-coupling scales to one. Equations~\eqref{eq:e7flowA} and~\eqref{eq:e7flowB} show four stages of the chain, each with its superpotential. Arrows point from antifundamentals to fundamentals, and the gauge singlets $M_\pm$, $M_0$ are not drawn.

\paragraph{Step 1: Higgsing to SU(4).} The $P_6$ equation gives $D^aQ^6_a=-1$. We align the vevs along the fifth color, which breaks $\SU(5)$ to $\SU(4)$, and $D^a$, $Q^6_a$ with $a\le4$ are eaten. Through $PDQ$ and $P_dDQ_d$, the flippers $P_{f\neq6}$ and $P_d$ become massive with $Q^f_5$ and $Q_{d,5}$; through $Q\Phi S$ and $QCR$, $\Phi_5$ and $C_5$ become massive with $S_6$ and $R_6$. The baryon term becomes $\langle Q^6_5\rangle\Pf A_{4\times4}$, a mass for the whole antisymmetric tensor of $\SU(4)$, and integrating it out through $A(\widehat{\Phi}\Phi+C_dC)$ generates the Pfaffian term of $W_1$. The components $u_a=A_{a5}$ survive as one more antifundamental of $\SU(4)$, which will become the sixth flavor. The singlets $\beta\equiv \widehat{\Phi}_5$ and $\gamma\equiv C_{d,5}$, a doublet of $\Sp(2)$ and one of $\SU(2)_{\rm fake}$, also survive and flip $u\Phi$ and $uC$; they are not drawn. Now $Q$, $S$ and $R$ carry the flavor index $f=1,\dots,5$. The result is the first quiver of Eq.~\eqref{eq:e7flowA}, with gauge group $\SU(4)\times\Sp(2)\times\SU(2)_g$.

\paragraph{Step 2: the bottom node.} The node $\SU(2)_g$ has eight doublets, $Q_{d,a}$, $S_d$ and $R_d$. We dualize it in the self-dual frame with the split $4+4$, $Q_{d,a}$ on one side and $(S_d,R_d)$ on the other, which keeps only the sixteen mixed mesons \cite{CSST}. The dual node $\SU(2)_k$ has doublets $l^a$, a fundamental of $\SU(4)$, $\sigma$ and $\rho$; the mesons are $N=Q_dS_d$ and $K=Q_dR_d$. The unmixed bilinears map to dual baryons, $Q_dQ_d\to\epsilon\,l^2$ and $R_dR_d\to\sigma^2$, so that
\begin{align*}
W_2={}&\Pf_4\big(\widehat{\Phi}\Phi+C_dC\big)+u\big(\beta \Phi+\gamma C\big)+Q\Phi S+QCR\\
&+N\widehat{\Phi}+KC_d+Nl\sigma+Kl\rho+M_+\sigma^2+M_0KC+M_-\,\epsilon_c\,l^2C^2 .
\end{align*}
The mesons $N$ and $K$ are massive with $\widehat{\Phi}$ and $C_d$. Integrating out the pairs sets $\widehat{\Phi}=-l\sigma$ and $C_d=-l\rho-M_0C$, which leaves the second quiver of Eq.~\eqref{eq:e7flowA}. Its $\SU(4)$ node has exactly six flavors: the antifundamentals $F_I=(Q^1,\dots,Q^5,u)$, and the fundamentals $(\Phi_1,\Phi_2,C_1,C_2,l_1,l_2)$.
\begin{equation}\label{eq:e7flowA}
\begin{array}{@{}c@{\hspace{5mm}}c@{\hspace{5mm}}c@{}}
\text{\footnotesize Step 1: after the Higgsing} & & \text{\footnotesize Step 2: $\SU(4)$ with six flavors}\\[3pt]
\vcenter
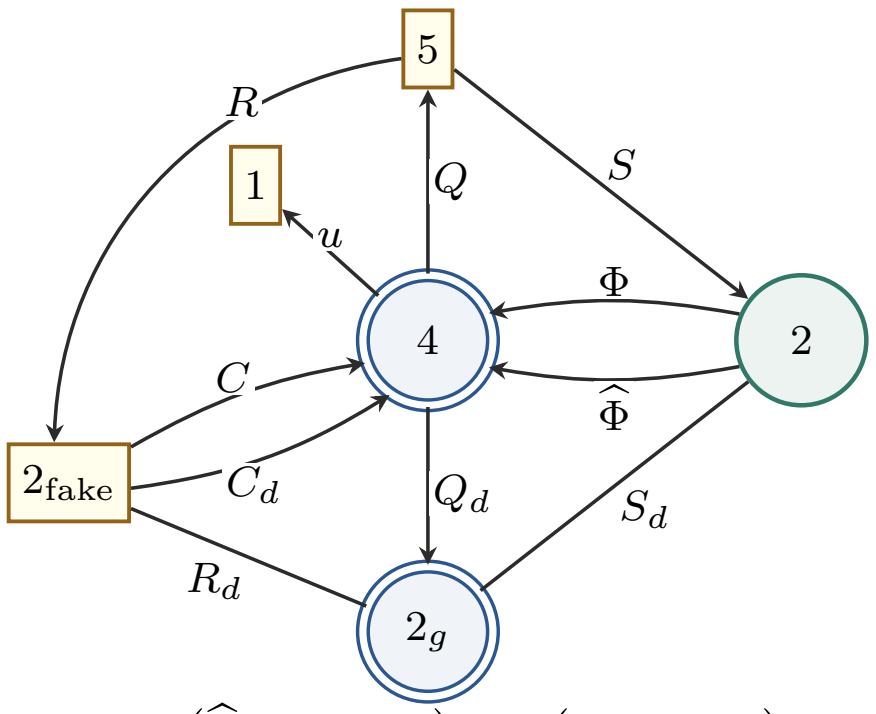
{\hbox{\begin{tikzpicture}[x=.95cm,y=.82cm,font=\footnotesize]
\node[suq](Z) at (0,0){$4$};
\node[qbox](F) at (0,2.35){$5$};
\node[spq](H) at (2.6,0){$2$};
\node[suq](U) at (0,-2.35){$2_g$};
\node[qbox](o) at (-1.2,1.25){$1$};
\node[qbox](L) at (-2.5,-1.15){$2_{\rm fake}$};
\draw[ed](Z)--node[labelq,right]{$Q$}(F);
\draw[ed](F)--node[labelq,above right]{$S$}(H);
\draw[ed](F.200) to[bend right=40]node[labelq,left,pos=.25]{$R$}(L.110);
\draw[ed](H.157) to[bend right=10]node[labelq,above]{$\Phi$}(Z.24);
\draw[ed](H.203) to[bend left=10]node[labelq,below]{$\widehat{\Phi}$}(Z.336);
\draw[ed](L.30) to[bend left=10]node[labelq,above,pos=.45]{$C$}(Z.200);
\draw[ed](L.355) to[bend right=12]node[labelq,below,pos=.45]{$C_d$}(Z.235);
\draw[ed](Z)--node[labelq,above,pos=.5]{$u$}(o);
\draw[ed](Z)--node[labelq,right,pos=.55]{$Q_d$}(U);
\draw[e](H)--node[labelq,below right]{$S_d$}(U);
\draw[e](L)--node[labelq,below left]{$R_d$}(U);
\end{tikzpicture}}}
&
\begin{array}{c}\text{\footnotesize duality of $\SU(2)_g$}\\[-2pt]\xrightarrow{\hspace{17mm}}\\[-2pt]\text{\footnotesize integrate out $N$, $K$}\end{array}
&
\vcenter{\hbox{\begin{tikzpicture}[x=.95cm,y=.82cm,font=\footnotesize]
\node[suq](Z) at (0,0){$4$};
\node[qbox](F) at (0,2.35){$5$};
\node[spq](H) at (2.6,0){$2$};
\node[suq](K) at (0,-2.35){$2_k$};
\node[qbox](o) at (-1.2,1.25){$1$};
\node[qbox](L) at (-2.5,-1.15){$2_{\rm fake}$};
\draw[ed](Z)--node[labelq,right]{$Q$}(F);
\draw[ed](F)--node[labelq,above right]{$S$}(H);
\draw[ed](F.200) to[bend right=40]node[labelq,left,pos=.25]{$R$}(L.110);
\draw[ed](H)--node[labelq,above]{$\Phi$}(Z);
\draw[ed](L)--node[labelq,above,pos=.45]{$C$}(Z);
\draw[ed](Z)--node[labelq,above,pos=.5]{$u$}(o);
\draw[ed](K)--node[labelq,right,pos=.45]{$l$}(Z);
\draw[e](H)--node[labelq,below right]{$\sigma$}(K);
\draw[e](L)--node[labelq,below left]{$\rho$}(K);
\end{tikzpicture}}}
\\[4pt]
\text{\small$\begin{aligned}
W_1={}&\Pf_4\big(\widehat{\Phi}\Phi+C_dC\big)+u\big(\beta \Phi+\gamma C\big)\\
&+Q\Phi S+QCR+Q_d\widehat{\Phi}S_d+Q_dC_dR_d\\
&+M_+R_d^2+M_0R_d(Q_dC)+M_-(Q_dC)^2
\end{aligned}$}
& &
\text{\small$\begin{aligned}
W_3={}&\Pf_4\big(l\sigma \Phi+(l\rho+M_0C)C\big)+u\big(\beta \Phi+\gamma C\big)\\
&+Q\Phi S+QCR+M_+\sigma^2+M_-\,\epsilon_c\,l^2C^2
\end{aligned}$}
\end{array}
\end{equation}

\newpage
\paragraph{Step 3: the color node.} Seiberg duality \cite{Seiberg95} replaces $\SU(4)$ with $\SU(6-4)=\SU(2)_c$. The dual quarks are $q^I$ and the bifundamentals $b$, $z$ and $\widetilde{\ell}$ with $\Sp(2)$, $2_{\rm fake}$ and $\SU(2)_k$. Here $\widetilde{\ell}$ is dual to $l$. The mesons $F_I\Phi$ and $F_IC$ are massive with their flippers $S_f$, $\beta$, $R_f$ and $\gamma$, while the six mesons $N_I=F_Il$ remain and couple as $N_Iq^I\widetilde{\ell}$. A baryon of $\SU(4)$ built from four of the six fundamentals maps to the baryon of $\SU(2)_c$ built from the dual quarks of the other two. The terms of the Pfaffian therefore map as $\epsilon(llCC)\to\det b$, $\epsilon(ll\Phi\Phi)\to\det z$, $\epsilon(ll\Phi C)\to(bz)$ and $\epsilon(l\Phi CC)\to(b\widetilde{\ell})$. The gauge group is now $\SU(2)_c\times\Sp(2)\times\SU(2)_k$, where $\Sp(2)$ couples only to $b$ and $\sigma$, and
\begin{align*}
W_4={}&\textstyle\sum_{I=1}^6N_Iq^I\widetilde{\ell}+M_-\det b+M_+\det\sigma+M_0\langle b\sigma,\widetilde{\ell}\rangle+\langle b\sigma,z\rho\rangle\\
&+\det\sigma\det z+\det b\det\rho .
\end{align*}

\paragraph{Step 4: one SU(2) is left.} The $\Sp(2)$ node sees only $b$ and $\sigma$, that is, four doublets. Its moduli space is quantum deformed \cite{Seiberg94,IP95}. In terms of the mesons $\Pi_b=\det b$, $\Pi_\sigma=\det\sigma$ and $X=b\sigma$, the constraint $\Pi_b\Pi_\sigma-\det X=1$ is imposed by the Lagrange multiplier $\lambda$ in $W_5$. This is the first quiver of Eq.~\eqref{eq:e7flowB}, where $X$ is drawn thick and the singlets $\Pi_b$, $\Pi_\sigma$ and $\lambda$ are not drawn. The equations of $M_-$ and $M_+$ set $\Pi_b=\Pi_\sigma=0$, so that $\det X=-1$. The vev of $X$ is invertible and identifies $\SU(2)_c\times\SU(2)_k$ with its diagonal subgroup, and $M_\pm$ pair up with $\Pi_{b,\sigma}$.

\paragraph{Step 5: the adjoint and the fake doublets.} Under the diagonal $\SU(2)$, $\widetilde{\ell}$ decomposes as $\mathbf1\oplus\mathbf3$. The term $M_0\langle X,\widetilde{\ell}\rangle$ makes $M_0$ massive with the singlet, and the triplet is the adjoint $\Phi_{\rm adj}$. The term $\langle X,z\rho\rangle$ gives $z$ and $\rho$ the mass matrix $X\otimes\epsilon_{\rm fake}$, of rank four, which removes the whole $\SU(2)_{\rm fake}$ sector. The same vev that identifies the last two gauge nodes therefore gives a mass to all doublets of $\SU(2)_{\rm fake}$. What remains is the second quiver of Eq.~\eqref{eq:e7flowB}: twelve doublets $(N_I,q^I)$ in the vector of $\mathfrak{so}(12)$, that is, $\mathcal N=2$ $\SU(2)$ with six flavors, which is infrared free, $b_0=4-6=-2$. The chain thus realizes the flow to infrared-free $\mathcal N=2$ SQCD for an explicit representative of the mass orbit.
\begin{equation}\label{eq:e7flowB}
\begin{array}{@{}c@{\hspace{7mm}}c@{\hspace{7mm}}c@{}}
\text{\footnotesize Step 4: after the confinement of $\Sp(2)$} & & \text{\footnotesize Step 5: $\mathcal N=2$ $\SU(2)$ with six flavors}\\[3pt]
\vcenter
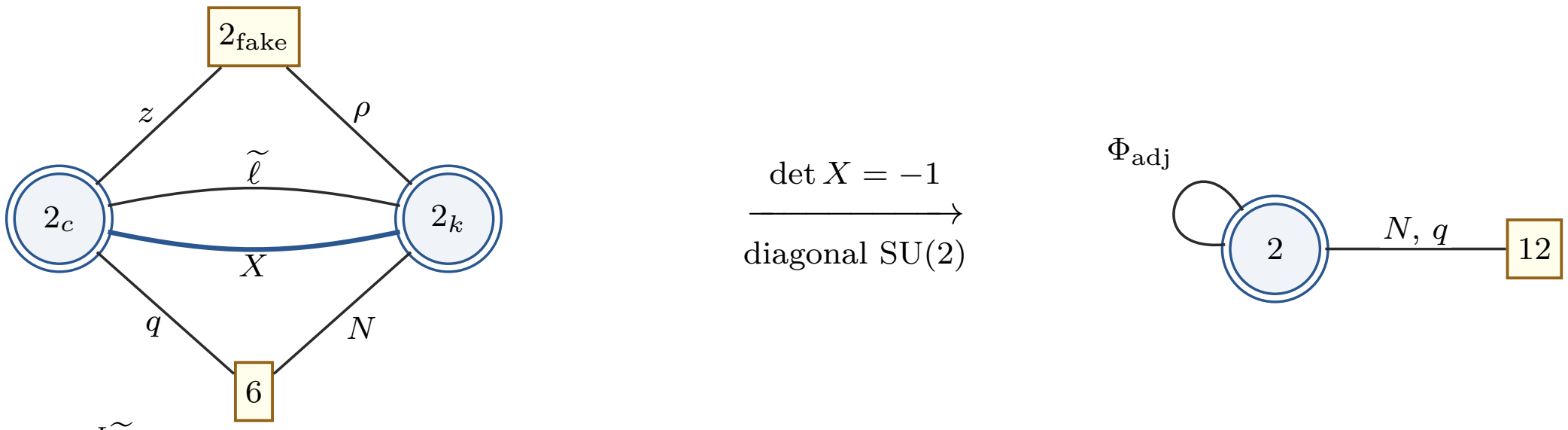
{\hbox{\begin{tikzpicture}[x=.95cm,y=.82cm,font=\footnotesize]
\node[suq](c) at (0,0){$2_c$};
\node[suq](k) at (3.6,0){$2_k$};
\node[qbox](F) at (1.8,-1.85){$6$};
\node[qbox](L) at (1.8,1.95){$2_{\rm fake}$};
\draw[e](c.15) to[bend left=12]node[labelq,above,pos=.5]{$\widetilde{\ell}$}(k.165);
\draw[e,draw=gblue,line width=1.2pt](c.345) to[bend right=12]node[labelq,below,pos=.5]{$X$}(k.195);
\draw[e](c)--node[labelq,below left]{$q$}(F);
\draw[e](k)--node[labelq,below right]{$N$}(F);
\draw[e](c)--node[labelq,above left]{$z$}(L);
\draw[e](k)--node[labelq,above right]{$\rho$}(L);
\end{tikzpicture}}}
&
\begin{array}{c}\text{\footnotesize $\det X=-1$}\\[-2pt]\xrightarrow{\hspace{17mm}}\\[-2pt]\text{\footnotesize diagonal $\SU(2)$}\end{array}
&
\vcenter{\hbox{\begin{tikzpicture}[x=.95cm,y=.82cm,font=\footnotesize]
\node[suq](g) at (0,0){$2$};
\node[qbox](G) at (2.4,0){$12$};
\draw[e](g)--node[labelq,above]{$N,\,q$}(G);
\draw[e](g.130) .. controls +(-.5,.9) and +(-.9,-.1) .. (g.175);
\node[labelq] at (-1.25,1.02){$\Phi_{\rm adj}$};
\end{tikzpicture}}}
\\[4pt]
\text{\small$\begin{aligned}
W_5={}&\textstyle\sum_IN_Iq^I\widetilde{\ell}+M_-\Pi_b+M_+\Pi_\sigma\\
&+M_0\langle X,\widetilde{\ell}\rangle+\langle X,z\rho\rangle+\Pi_\sigma\det z+\Pi_b\det\rho\\
&+\lambda\big(\Pi_b\Pi_\sigma-\det X-1\big)
\end{aligned}$}
& &
\text{\small$\displaystyle W_{\rm IR}=\sum_{I=1}^6N_I\,\Phi_{\rm adj}\,q^I$}
\end{array}
\end{equation}

\clearpage
\section{The rank-one GHLS quivers}\label{app:ghls}
Under the mass deformations listed in Figs.~\ref{fig:e7} and~\ref{fig:c3} the SCFTs flow to $E_6$ and to the Argyres--Wittig theory, described by the rank-one GHLS quivers \cite[Eq.~(3.22)]{GHLS} and \cite[Eq.~(3.11)]{GHLS}. The flow from Fig.~\ref{fig:c3} to the GHLS quiver for Argyres--Wittig is classical: the deformation $-P^1+Q_1^{\tens}SQ_{\star0}$ Higgses $\SU(4)$ to $\SU(3)$ and leaves exactly its superpotential \cite{companion}. The flow from Fig.~\ref{fig:e7} to the GHLS quiver for $E_6$ remains to be derived (see Open questions). We redraw them in Figs.~\ref{fig:e6} and~\ref{fig:c2}, with conjugate color conventions for $E_6$, and with the GHLS $\U(1)_z$ written as $\SO(2)_I$ for Argyres--Wittig. In Fig.~\ref{fig:e6} the subscript of an irrep is its charge $q_O$, normalized as in Figs.~\ref{fig:e8} and~\ref{fig:e7}; the GHLS charge is $q_y=-q_O$ \cite[Eq.~(3.22a)]{GHLS}. In Fig.~\ref{fig:c2} the moment map of $\SO(2)_I$ is the flipper $\phi$. In both quivers a linear term in a singlet gives a classical flow to an $\mathcal N=2$ gauge theory \cite{GHLS}. For $E_6$ the direct integral agrees with the index of the SCFT through $x^{20}$. For Argyres--Wittig, at unit flavor fugacities we find agreement through $q^8$ with the Schur limit of the twisted $A_2$ fixture \cite[Eq.~(3.30)]{BeemPeelaers} (Table~\ref{tab:schur6}).

\figSix
\figCtwo


\begin{thebibliography}{99}
\bibitem{MN6} J.~A.~Minahan and D.~Nemeschansky,
\href{https://doi.org/10.1016/S0550-3213(96)00552-4}{Nucl. Phys. B \textbf{482} (1996) 142}, \arx{hep-th/9608047}.
\bibitem{MN78} J.~A.~Minahan and D.~Nemeschansky,
\href{https://doi.org/10.1016/S0550-3213(97)00039-4}{Nucl. Phys. B \textbf{489} (1997) 24}, \arx{hep-th/9610076}.
\bibitem{MS1} K.~Maruyoshi and J.~Song, \href{https://doi.org/10.1103/PhysRevLett.118.151602}{Phys. Rev. Lett. \textbf{118}, 151602 (2017)}, \arx{1606.05632}.
\bibitem{MS2} K.~Maruyoshi and J.~Song, JHEP \textbf{02} (2017) 075, \arx{1607.04281}.
\bibitem{companion} S.~Benvenuti, \textit{$\mathcal N=1$ Lagrangians with supersymmetry enhancement for D-type conformal matter on a torus}, to appear.
\bibitem{AMSnonprincipal} P.~Agarwal, K.~Maruyoshi and J.~Song, JHEP \textbf{12} (2016) 103, \arx{1610.05311}.
\bibitem{ASS} P.~Agarwal, A.~Sciarappa and J.~Song, JHEP \textbf{10} (2017) 211, \arx{1707.04751}.
\bibitem{BG} S.~Benvenuti and S.~Giacomelli, JHEP \textbf{10} (2017) 106, \arx{1707.05113}.
\bibitem{BGstab} S.~Benvenuti and S.~Giacomelli, \href{https://doi.org/10.1103/PhysRevLett.119.251601}{Phys. Rev. Lett. \textbf{119}, 251601 (2017)}, \arx{1706.02225}.
\bibitem{BGseq} S.~Benvenuti and S.~Giacomelli, \href{https://doi.org/10.1007/JHEP10(2017)173}{JHEP \textbf{10} (2017) 173}, \arx{1706.04949}.
\bibitem{ChoSong} M.~Cho and J.~Song, \arx{2609.06995} (2026).
\bibitem{LRSW} K.-H.~Lee, S.~S.~Razamat, J.~Song and T.~Waddleton, \arx{2611.10118} (2026).
\bibitem{oldE6} G.~Zafrir, \href{https://doi.org/10.1007/JHEP12(2020)098}{JHEP \textbf{12} (2020) 098}, \arx{1912.09348}.
\bibitem{GHLS} I.~Garc\'ia Etxebarria, B.~Heidenreich, M.~Lotito and A.~K.~Sorout,
\href{https://doi.org/10.1007/JHEP03(2022)140}{JHEP \textbf{03} (2022) 140}, \arx{2111.08022}.
\bibitem{qSO} I.~Garc\'ia-Etxebarria and B.~Heidenreich, \href{https://doi.org/10.1007/JHEP09(2015)032}{JHEP \textbf{09} (2015) 032}, \arx{1506.03090}.
\bibitem{Jiang} H.~Jiang, \arx{2610.09504} (2026).
\bibitem{ZN3} G.~Zafrir, JHEP \textbf{01} (2021) 062, \arx{2007.14955}.
\bibitem{GRW} A.~Gadde, S.~S.~Razamat and B.~Willett, \href{https://doi.org/10.1103/PhysRevLett.115.171604}{Phys. Rev. Lett. \textbf{115} (2015) 171604}, \arx{1505.05834}.
\bibitem{oldE7} P.~Agarwal, K.~Maruyoshi and J.~Song, \href{https://doi.org/10.1007/JHEP05(2018)193}{JHEP \textbf{05} (2018) 193}, \arx{1802.05268}.
\bibitem{DG} T.~Dimofte and D.~Gaiotto, \href{https://doi.org/10.1007/JHEP10(2012)129}{JHEP \textbf{10} (2012) 129}, \arx{1209.1404}.
\bibitem{RZE8} S.~S.~Razamat and G.~Zafrir, \href{https://doi.org/10.1007/JHEP11(2017)115}{JHEP \textbf{11} (2017) 115}, \arx{1709.06106}.
\bibitem{RSZ1} S.~S.~Razamat, O.~Sela and G.~Zafrir, \href{https://doi.org/10.1103/PhysRevLett.120.071604}{Phys. Rev. Lett. \textbf{120}, 071604 (2018)}, \arx{1711.02789}.
\bibitem{RSZ2} S.~S.~Razamat, O.~Sela and G.~Zafrir, \href{https://doi.org/10.1007/JHEP10(2018)163}{JHEP \textbf{10} (2018) 163}, \arx{1809.00541}.
\bibitem{RZgauged} S.~S.~Razamat and G.~Zafrir, \href{https://doi.org/10.1007/JHEP06(2020)176}{JHEP \textbf{06} (2020) 176}, \arx{2003.01843}.
\bibitem{MQ} A.~Bourget, J.~F.~Grimminger, A.~Hanany, M.~Sperling, G.~Zafrir and Z.~Zhong,
\href{https://doi.org/10.1007/JHEP09(2020)189}{JHEP \textbf{09} (2020) 189}, \arx{2006.16994}.
\bibitem{IW} K.~Intriligator and B.~Wecht, Nucl. Phys. B \textbf{667} (2003) 183, \arx{hep-th/0304128}.
\bibitem{IS96} K.~Intriligator and N.~Seiberg, \href{https://doi.org/10.1016/0370-2693(96)01088-X}{Phys. Lett. B \textbf{387} (1996) 513}, \arx{hep-th/9607207}.
\bibitem{BTX} F.~Benini, Y.~Tachikawa and D.~Xie, \href{https://doi.org/10.1007/JHEP09(2010)063}{JHEP \textbf{09} (2010) 063}, \arx{1007.0992}.
\bibitem{ALLM} P.~Argyres, M.~Lotito, Y.~L\"u and M.~Martone, JHEP \textbf{02} (2018) 003, \arx{1609.04404}.
\bibitem{OneInst} S.~Benvenuti, A.~Hanany and N.~Mekareeya, \href{https://doi.org/10.1007/JHEP06(2010)100}{JHEP \textbf{06} (2010) 100}, \arx{1005.3026}.
\bibitem{AW} P.~C.~Argyres and J.~R.~Wittig,
\href{https://doi.org/10.1088/1126-6708/2008/01/074}{JHEP \textbf{01} (2008) 074}, \arx{0712.2028}.
\bibitem{MLDE} C.~Beem and L.~Rastelli, \href{https://doi.org/10.1007/JHEP08(2018)114}{JHEP \textbf{08} (2018) 114}, \arx{1707.07679}.
\bibitem{IM} Y.~Imamura and S.~Murayama, \href{https://doi.org/10.1093/ptep/ptac126}{Prog. Theor. Exp. Phys. \textbf{2022}, 113B01 (2022)}, \arx{2110.14897}.
\bibitem{Evtikhiev} M.~Evtikhiev, \href{https://doi.org/10.1007/JHEP04(2018)120}{JHEP \textbf{04} (2018) 120}, \arx{1708.08307}.
\bibitem{BBT} F.~Benini, S.~Benvenuti and Y.~Tachikawa, \href{https://doi.org/10.1088/1126-6708/2009/09/052}{JHEP \textbf{09} (2009) 052}, \arx{0906.0359}.
\bibitem{OTZ} K.~Ohmori, Y.~Tachikawa and G.~Zafrir,
\href{https://doi.org/10.1007/JHEP04(2019)006}{JHEP \textbf{04} (2019) 006}, \arx{1812.04637}.
\bibitem{FHMZ} G.~Ferlito, A.~Hanany, N.~Mekareeya and G.~Zafrir,
\href{https://doi.org/10.1007/JHEP07(2018)061}{JHEP \textbf{07} (2018) 061}, \arx{1712.06604}.
\bibitem{Zafrir} G.~Zafrir, \href{https://doi.org/10.1007/JHEP01(2017)097}{JHEP \textbf{01} (2017) 097}, \arx{1605.08337}.
\bibitem{DVX} M.~Del Zotto, C.~Vafa and D.~Xie, \href{https://doi.org/10.1007/JHEP11(2015)123}{JHEP \textbf{11} (2015) 123}, \arx{1504.08348}.
\bibitem{SWflows} P.~C.~Argyres, M.~Lotito, Y.~L\"u and M.~Martone, \href{https://doi.org/10.1007/JHEP02(2018)002}{JHEP \textbf{02} (2018) 002}, \arx{1601.00011}.
\bibitem{MZ} M.~Martone and G.~Zafrir, \href{https://doi.org/10.1007/JHEP08(2021)017}{JHEP \textbf{08} (2021) 017}, \arx{2106.00686}.
\bibitem{TWZ} Y.~Tachikawa, Y.~Wang and G.~Zafrir, \href{https://doi.org/10.1007/JHEP06(2018)163}{JHEP \textbf{06} (2018) 163}, \arx{1804.09143}.
\bibitem{Berkooz} M.~Berkooz, \href{https://doi.org/10.1016/0550-3213(95)00415-B}{Nucl. Phys. B \textbf{452}, 513 (1995)}, \arx{hep-th/9505067}.
\bibitem{BBS} S.~Bajeot, S.~Benvenuti and M.~Sacchi, \href{https://doi.org/10.1007/JHEP08(2023)042}{JHEP \textbf{08} (2023) 042}, \arx{2305.10274}.
\bibitem{BBconf} S.~Bajeot and S.~Benvenuti, \href{https://doi.org/10.1007/JHEP11(2022)071}{JHEP \textbf{11} (2022) 071}, \arx{2201.11049}.
\bibitem{BHPS} L.~E.~Bottini, C.~Hwang, S.~Pasquetti and M.~Sacchi, \href{https://doi.org/10.1007/JHEP05(2022)069}{JHEP \textbf{05} (2022) 069}, \arx{2201.11090}.
\bibitem{BBseq} S.~Bajeot and S.~Benvenuti, \href{https://doi.org/10.1007/JHEP10(2022)007}{JHEP \textbf{10} (2022) 007}, \arx{2206.11364}.
\bibitem{BB24} S.~Bajeot and S.~Benvenuti, \href{https://doi.org/10.1007/JHEP08(2024)197}{JHEP \textbf{08} (2024) 197}, \arx{2212.11217}.
\bibitem{AMM} A.~Amariti, F.~Mantegazza and D.~Morgante, JHEP \textbf{05} (2024) 188, \arx{2307.14146}.
\bibitem{BCPS} S.~Benvenuti, R.~Comi, S.~Pasquetti and M.~Sacchi, \href{https://doi.org/10.1007/JHEP04(2025)056}{JHEP \textbf{04} (2025) 056}, \arx{2407.11134}.
\bibitem{BCP} S.~Benvenuti, R.~Comi and S.~Pasquetti, \href{https://doi.org/10.1007/JHEP09(2025)171}{JHEP \textbf{09} (2025) 171}, \arx{2410.19049}.
\bibitem{AGMZ} A.~Amariti, P.~Glorioso, C.~Mascherpa and A.~Zanetti, \arx{2512.10495} (2025).
\bibitem{BDMMR} C.~Beem, A.~Deb, M.~Martone, C.~Meneghelli and L.~Rastelli, \href{https://doi.org/10.1007/JHEP12(2024)004}{JHEP \textbf{12} (2024) 004}, \arx{2407.01674}.
\bibitem{GRRY} A.~Gadde, L.~Rastelli, S.~S.~Razamat and W.~Yan, \href{https://doi.org/10.1007/s00220-012-1607-8}{Commun. Math. Phys. \textbf{319} (2013) 147}, \arx{1110.3740}.
\bibitem{LPR} M.~Lemos, W.~Peelaers and L.~Rastelli, \href{https://doi.org/10.1007/JHEP05(2014)120}{JHEP \textbf{05} (2014) 120}, \arx{1212.1271}.
\bibitem{BeemPeelaers} C.~Beem and W.~Peelaers, \href{https://doi.org/10.21468/SciPostPhys.12.5.172}{SciPost Phys. \textbf{12} (2022) 172}, \arx{2005.12282}.
\bibitem{CDtinkerD} O.~Chacaltana and J.~Distler, \href{https://doi.org/10.1007/JHEP02(2013)110}{JHEP \textbf{02} (2013) 110}, \arx{1106.5410}.
\bibitem{CDT} O.~Chacaltana, J.~Distler and Y.~Tachikawa,
\href{https://doi.org/10.1007/JHEP05(2015)075}{JHEP \textbf{05} (2015) 075}, \arx{1212.3952}.
\bibitem{Beratto} E.~Beratto, S.~Giacomelli, N.~Mekareeya and M.~Sacchi,
\href{https://doi.org/10.1007/JHEP09(2020)161}{JHEP \textbf{09} (2020) 161}, \arx{2007.05019}.
\bibitem{BLLPRR} C.~Beem, M.~Lemos, P.~Liendo, W.~Peelaers, L.~Rastelli and B.~C.~van Rees, \href{https://doi.org/10.1007/s00220-014-2272-x}{Commun. Math. Phys. \textbf{336} (2015) 1359}, \arx{1312.5344}.
\bibitem{Beem} C.~Beem, \href{https://doi.org/10.1103/PhysRevLett.122.241603}{Phys. Rev. Lett. \textbf{122}, 241603 (2019)}, \arx{1812.06099}.
\bibitem{GRRYE6} A.~Gadde, L.~Rastelli, S.~S.~Razamat and W.~Yan, \href{https://doi.org/10.1007/JHEP08(2010)107}{JHEP \textbf{08} (2010) 107}, \arx{1003.4244}.
\bibitem{Song} J.~Song, \arx{2109.05588}.
\bibitem{ARSW} O.~Aharony, S.~S.~Razamat, N.~Seiberg and B.~Willett, \href{https://doi.org/10.1007/JHEP07(2013)149}{JHEP \textbf{07} (2013) 149}, \arx{1305.3924}.
\bibitem{Jafferis} D.~L.~Jafferis, \href{https://doi.org/10.1007/JHEP05(2012)159}{JHEP \textbf{05} (2012) 159}, \arx{1012.3210}.
\bibitem{CDFKS} C.~Closset, T.~T.~Dumitrescu, G.~Festuccia, Z.~Komargodski and N.~Seiberg, \href{https://doi.org/10.1007/JHEP10(2012)053}{JHEP \textbf{10} (2012) 053}, \arx{1205.4142}.
\bibitem{BP} S.~Benvenuti and S.~Pasquetti, \href{https://doi.org/10.1007/JHEP05(2012)099}{JHEP \textbf{05} (2012) 099}, \arx{1105.2551}.
\bibitem{GY} A.~Gadde and W.~Yan, \href{https://doi.org/10.1007/JHEP12(2012)003}{JHEP \textbf{12} (2012) 003}, \arx{1104.2592}.
\bibitem{Ardehali} A.~Arabi Ardehali, \href{https://doi.org/10.1007/JHEP07(2016)025}{JHEP \textbf{07} (2016) 025}, \arx{1512.03376}.
\bibitem{CDSW} F.~Cachazo, M.~R.~Douglas, N.~Seiberg and E.~Witten, \href{https://doi.org/10.1088/1126-6708/2002/12/071}{JHEP \textbf{12} (2002) 071}, \arx{hep-th/0211170}.
\bibitem{CSST} C.~Cs\'aki, M.~Schmaltz, W.~Skiba and J.~Terning, Phys.\ Rev.\ D \textbf{56} (1997) 1228, \arx{hep-th/9701191}.
\bibitem{Seiberg95} N.~Seiberg, Nucl.\ Phys.\ B \textbf{435} (1995) 129, \arx{hep-th/9411149}.
\bibitem{Seiberg94} N.~Seiberg, Phys.\ Rev.\ D \textbf{49} (1994) 6857, \arx{hep-th/9402044}.
\bibitem{IP95} K.~Intriligator and P.~Pouliot, Phys.\ Lett.\ B \textbf{353} (1995) 471, \arx{hep-th/9505006}.
\end{thebibliography}
\end{document}